\documentclass[11pt,onecolumn,journal,letterpaper]{IEEEtran}
\usepackage[T1]{fontenc}
\usepackage{amsmath,amssymb,amsthm,mathtools}
\usepackage{array,booktabs,enumitem,float,graphicx,xcolor}
\usepackage[bookmarksnumbered=true,pdfusetitle]{hyperref}
\hypersetup{hidelinks}
\setlist{leftmargin=*,itemsep=1pt,topsep=4pt}
\newtheorem{theorem}{Theorem}[section]
\newtheorem{lemma}[theorem]{Lemma}
\newtheorem{proposition}[theorem]{Proposition}
\newtheorem{corollary}[theorem]{Corollary}
\theoremstyle{definition}\newtheorem{definition}[theorem]{Definition}
\theoremstyle{remark}\newtheorem{remark}[theorem]{Remark}
\newcommand{\E}{\mathbb E}
\newcommand{\Pp}{\mathbb P}
\newcommand{\R}{\mathbb R}
\newcommand{\one}{\mathbf1}
\newcommand{\diag}{\operatorname{diag}}

\newcommand{\cL}{\mathcal L}
\newcommand{\cA}{\mathcal A}
\newcommand{\FTL}{\mathrm{FTL}}
\newcommand{\MFTL}{M^{\texttt{FTL}}}
\newcommand{\dd}{\,\mathrm d}
\newcommand{\widebar}[1]{\overline{#1}}

\hypersetup{pdftitle={Yes, Follow the Leader! On Optimal Gaussian Scanning},pdfauthor={Tohar Yair Simchi, Yuval Kochman, and Oron Sabag}}
\title{Yes, Follow the Leader!\\On Optimal Gaussian Scanning}
\author{Tohar Yair Simchi, Yuval Kochman, and Oron Sabag}
\begin{document}
\maketitle
\begin{abstract}
One of \(n\) independent Gaussian channels carries a signal of known amplitude. A receiver listens to one channel at a time and chooses when to stop and which channel to declare. We prove a disputed 1966 claim that, from a uniform prior, following the most likely channel minimizes the mean time to reach {any target confidence}. The converse proof bounds the mean time any scanning policy needs to reach a given value of the geometric mean (GM) of the posterior probabilities. Ideal follow-the-leader (FTL) attains this bound and first reaches each GM level with equally likely rivals, {the configuration that minimizes posterior MAP error at that GM level}. Since ideal FTL may require infinitely many switches in finite time, we introduce a slight modification, \(\delta\)-FTL, that reaches {the target confidence} with mean time arbitrarily close to the optimum. The resulting accuracy--mean-time curve also gives {the minimum mean time under the worst-channel criterion} and the optimal time-penalized Bayes risk. Two extensions follow directly. With unit-norm linear measurements, the normalized difference between the leader and the average of its rivals reduces the minimum mean time to \((n-1)/n\) of that required by channel selection. For posterior loss functions such as Shannon and Rényi entropy, the optimization reduces to choosing a distribution of target GM levels. For three channels and {an arbitrary full-support prior}, we determine the optimal time-penalized Bayes risk and the corresponding stopping and observation rules. Two boundary curves determine when to stop and, during continuation, when to observe a leader or a runner-up.
\end{abstract}
\section{Introduction}\label{sec:intro}
Suppose that one of \(n\) independent Gaussian channels carries a signal of known amplitude, while the others carry only noise. To identify the signal channel, a receiver that can listen to only one channel at a time must decide where to listen next and when to stop. These choices are central to \emph{sequential experimental design}~\cite{Chernoff,HJM} and also arise when identifying the best option in \emph{multi-armed bandits}~\cite{GKBAI}. In bandits that aim to maximize cumulative reward, the exploration--exploitation tradeoff is between learning about other options and choosing the one that currently appears best~\cite{KG}.

Literature on the Gaussian problem dates back to the 1960s. A version of the problem with two channels, where the signal may also be absent, is found in~\cite{LS}. For the case of exactly one signal among finitely many channels, Posner and Rumsey~\cite{PR} and Zigangirov~\cite{Zig} independently proposed the \emph{follow-the-leader} (FTL) {policy}. The receiver observes a channel of largest current posterior probability and stops when that probability reaches {a target confidence}. Both papers derived the same expression for the {mean time} of FTL from the uniform prior. Posner and Rumsey claimed that FTL minimizes the mean time to {reach the target confidence for arbitrary priors}, a claim their limiting argument left unproved. Zigangirov considered a minimax criterion. By studying the Bayesian problem with a uniform prior and a cost per unit time, he argued that FTL minimizes the worst-channel {mean time} subject to a common error bound under every possible signal location.

The uniform-prior claim is striking because the same simple rule for choosing which channel to observe would be optimal at every {target confidence}. The dispute concerns both whether FTL is optimal under the uniform prior and how far its optimality extends to other priors. Klimko and Yackel~\cite{KY} later proposed a proof of FTL optimality for general priors. Ernst, Rogers, and Zhou~\cite{ERZ} identified an error in that proof and gave nonuniform priors at which another policy reaches {a fixed target confidence sooner} on average. They also reported difficulty verifying the 1966 minimax proof for the uniform prior. We likewise could not verify that proof.\footnote{Murtinu~\cite[Sec.~2.6]{Murtinu} claims that FTL is suboptimal even
under the uniform prior, presenting an apparent counterexample with three channels. Equation~(2.59)
of the thesis averages the FTL continuation value at two symmetric
displacements of order \(\sqrt{\delta}\). The sign test in~(2.62)
omits the quadratic Taylor term in this average, which contributes at
the same order \(\delta\) as the claimed improvement.}

We resolve the dispute for the uniform prior by giving a proof of the original claim that can be verified directly. We use the fluctuations of the posterior \emph{geometric mean} (GM) to lower bound the mean time any scanning policy needs to reach a prescribed GM level. From the uniform prior, ideal FTL attains this bound. 
{Further, as all rivals of the leading channel are equally likely, the leader has the largest possible posterior probability at a fixed GM level. Declaring the leader therefore gives {the smallest posterior MAP error at that level}.}

The resulting accuracy--mean-time curve gives the optimum under each of the three criteria discussed in Section~\ref{sec:uniform-curve}. For a prescribed error bound, the minimum {mean time} is the same {under the average and per-realization MAP error constraints}. The same curve gives the minimum worst-channel {mean time} when the error bound must hold under each signal location. Under a mean-time budget, inverting the curve gives the minimum {average MAP error}. For time-penalized Bayes risk, the receiver minimizes {average MAP error} plus \(c\) times {mean time}, where \(c\) is the cost per unit time. In all three problems the receiver chooses when to stop, so a mean-time budget allows it to stop early in some realizations and continue longer in others. We reserve scanning with a common fixed deadline for a sequel.\footnote{A fixed deadline can change the optimal linear measurement even from a uniform prior. Related fixed-sample results concern decision-error exponents in controlled sensing~\cite{NAV} and almost-sure rates of posterior concentration in bandits~\cite{Russo}.}

From the uniform prior, we determine the least mean time to realize any
{prescribed terminal GM distribution}. A receiver may seek a lower GM
when evidence accumulates quickly and stop at a higher GM when it
accumulates slowly. Even with this freedom, the least {mean time} is exactly the
average of the optimal mean times for the individual targets. To approach
this value, the receiver draws its target independently before the first
observation and uses \(\delta\)-FTL until the GM first
reaches that target. {The terminal GM has the prescribed distribution} for
every positive switching margin, and the {mean time} approaches the
optimum as the margin vanishes.

{At each target GM level, the posterior under this rule approaches a
one-leader posterior with equally likely rivals. For any bounded
continuous posterior loss minimized by such a posterior at each GM level,}
{it therefore suffices to optimize over the distribution of targets.
{Under an average loss constraint}, Theorem~\ref{thm:randomized-ftl} shows
that the receiver need only randomize between two {target confidences}.}
For MAP error, this recovers the accuracy--mean-time curve derived above. At each
mean-time budget, a single target corresponds to the optimal
{target confidence}. Optimizing over the distribution of target GM levels also gives the optimum for Shannon entropy and
all R\'enyi entropies of positive order. For Shannon entropy with \(n>2\)
and a small mean-time budget, the optimal limiting rule randomizes between stopping immediately
and running to confidence \(1-1/n\). Only the probability of running
depends on the budget.

For receivers that can observe a linear combination of the channels, we use the same basic proof strategy of bounding how quickly any policy can reach a given GM level.\footnote{An earlier spectrum-sensing scheme uses the sum of two channel observations to screen pairs, then samples one member of the selected pair to identify an unoccupied channel~\cite{GXL}.} We give a geometric condition on the feasible action set under which a single speed factor determines the entire accuracy--mean-time curve. Under a unit Euclidean norm constraint, the optimal measurement takes the difference between the leading channel and the average of its rivals, with coefficients normalized to unit length. Thus FTL extends to linear measurements:
it is optimal to distinguish the leader from its rivals while giving every rival the same weight. {At every target confidence},
the minimum mean time is \((n-1)/n\) times that required by channel
selection.

For some nonuniform priors, a policy in~\cite{ERZ} reaches {a target confidence sooner} on average than FTL. We minimize time-penalized Bayes risk for three channels {and every full-support prior, optimizing} both when to stop and which channel to observe. Two scalar differential equations determine the stopping and observation regions. In one continuation region it is optimal to observe the leader, in another the runner-up, and in a third either choice has the same cost.

To place these results in context, we first compare Gaussian scanning with earlier work on active hypothesis testing and then return to the question of exploration in bandits. In active hypothesis testing, each possible signal location is a hypothesis and each choice of channel is an experiment. The general theory gives asymptotically optimal sequential tests with controlled sensing~\cite{NAV} and bounds on the Bayes cost of identifying one of several hypotheses~\cite{NJ}. The anomaly search of Cohen and Zhao~\cite{CZ} gives a particularly close comparison. With one anomalous channel, one observation per step, and equal-variance Gaussian shifts, their rule samples the channel with the largest accumulated log-likelihood ratio. Under equal priors this is precisely FTL. Their optimality result holds as the cost per sample tends to zero. In continuous time we obtain the exact optimum at each positive cost per unit time and {each error bound}.

Why can a receiver learn enough by listening to the leader? In Gaussian scanning, the leader has zero drift whenever any rival carries the signal, so observing it tests it against every rival at once. In a bandit with unrelated reward means, sampling a rival can reveal a higher mean that observations of the leader alone could never detect, even though sampling the rival can cost immediate reward~\cite{KG}. For Gaussian rewards with unknown means, identifying the best option on a fixed instance requires an optimal mean sample count of order \(\log(1/\varepsilon)\) as {the error bound} \(\varepsilon\) vanishes~\cite{GKBAI,MT}. Requiring the optimal leading constant for expected cumulative regret as well forces that count to grow faster than \(\log(1/\varepsilon)\)~\cite[Th.~5]{YTJ}. In Gaussian scanning from a uniform prior, greater accuracy requires {a higher target confidence}, but the choice of which channel to observe is {the same at every target confidence}.

Section~\ref{sec:model} formulates the scanning problem. Section~\ref{sec:main} states the uniform-prior results for MAP error and Shannon information and gives the three-channel MAP policy {for arbitrary full-support priors. Section~\ref{sec:math-preliminaries}} develops the posterior dynamics, {expresses the ideal FTL mean time in terms of the posterior GM}, and studies the geometry of its level sets. Section~\ref{sec:uniform} proves the uniform-prior results, treats general posterior losses, and gives extensions to one-leader priors. Section~\ref{n3:section} constructs the arbitrary-prior value using the Bellman equations, and explicitly solves the latter for three channels. 
\section{Problem formulation}\label{sec:model}

\subsection[Notation]{{Notation}}\label{sec:notation}
{We use uppercase letters for random quantities
and the corresponding lowercase letters for their realizations or specified
values. For example, \(P_t\) denotes the random posterior at time \(t\), and
\(p\) denotes a fixed probability vector. For a stochastic process, omitting
the time subscript denotes the whole process, as in \(Z=(Z_t)_{t\ge0}\).
A stopping time in the subscript indicates evaluation at stopping, as in
\(Z_\tau\). When both time and channel appear as subscripts, the time comes
first, as in \(X_{t,i}\) and \(P_{t,i}\). We write \(\Pp_p^\pi\) and
\(\E_p^\pi\) for the probability law and expectation under policy \(\pi\)
starting from prior \(p\).}

\subsection{Channels and the receiver's observation}
There are \(n\ge2\) channels. Exactly one channel contains a signal, and its unknown index is \(H\in \{1,\ldots,n\}\). Before any measurements, \(\Pp(H=i)=p_i\), where \(p=(p_1,\ldots,p_n)\) {is the prior probability vector. We call \(p\) a full-support prior if \(p_i>0\) for every \(i\). Channel} \(i\) evolves according to
\begin{equation}\label{eq:channel-dynamics}
 \dd X_{t,i}=\one_{\{H=i\}}\dd t+\dd B_i(t),\qquad i=1,\ldots,n,
\end{equation}
with independent standard Brownian noises \(B_i\), independent of \(H\). Thus the \emph{signal channel} has a unit drift while every other channel has drift zero.
The choice of unit signal amplitude and unit noise variance rate is without loss of generality, since it amounts to choosing the units of time and observation.

At time \(t\), the receiver chooses an action vector \(a_t=(a_{t,1},\ldots,a_{t,n})\) that determines its measurement. For a unit vector \(a_t\), the observation is characterized by
\begin{align}\label{eq:def_meas}
  \dd Y_t=a_t\cdot\dd X_t=\sum_{i=1}^n a_{t,i}\dd X_{t,i},
\end{align}
where \(X_t\coloneqq(X_{t,1},\ldots,X_{t,n})\) and the dot denotes the Euclidean inner product.
Substituting \eqref{eq:channel-dynamics} into \eqref{eq:def_meas} gives
\begin{equation}\label{eq:model}
  \dd Y_t=\mu_{t,H}\dd t+\dd W_t,
\end{equation}
where \(\mu_{t,i}\coloneqq a_{t,i}\) is the observation drift under \(H=i\),
and \(W\) is a standard Brownian motion, as shown in Appendix~\ref{app:observation-details}.

In the \emph{channel selection} model, the receiver observes one channel at a time, i.e., the action \(a_t\) is one of the standard basis vectors \(e_i\). In that case, \(a_t=e_i\) gives \(\dd Y_t=\dd X_{t,i}\) in~\eqref{eq:def_meas}.

\subsection{Policies and posterior probabilities}\label{sec:policy-information}
The receiver's information is described by the filtration
\((\mathcal F_t)_{t\ge0}\) defined by
\[
  \mathcal F_t \coloneqq \sigma\bigl(\xi, Y_s : 0 \le s \le t\bigr),
\]
where \(\xi\) is the receiver's random seed, which is available at time zero
and is independent of \(H\) and the channel noises.

A \emph{policy} \(\pi=(a,\tau)\) consists of an
\((\mathcal F_t)\)-predictable action process \(a\) taking values in the
feasible action set \(\mathcal A\) and an \((\mathcal F_t)\)-stopping
time \(\tau\). The receiver's posterior distribution of \(H\) at time
\(t\) is
\begin{equation}\label{eq:posterior-probabilities}
 {P_t}\coloneqq({P_{t,1}},\ldots,{P_{t,n}}),\qquad
 {P_{t,i}}\coloneqq\Pp(H=i\mid\mathcal F_t).
\end{equation}
We write \(\Pp_p^\pi\) and \(\E_p^\pi\) for probability and expectation
under policy \(\pi\) {starting from \(P_0=p\)}.

We {write \(Q_t\coloneqq\max_i P_{t,i}\)} for the receiver's \emph{confidence} and \(Z_t=z({P_t})\) for the posterior GM, where
\(z(p)=(\prod_{i=1}^n p_i)^{1/n}\). 

\subsection{Feasible action sets and their speeds}\label{sec:eligible}
A feasible action set is a nonempty compact subset
\(\mathcal A\subseteq B_2\), where
\(B_2\coloneqq\{v\in\R^n:\|v\|_2\le1\}\).
Each action \(v\) specifies the drifts in \eqref{eq:model} at unit
noise variance rate. Adding a common constant to the coordinates
of \(v\) adds a known drift to the observation. Thus only the
\emph{centered drift vector} \({\mathsf{P}}v\) matters, where
\({\mathsf{P}}\coloneqq I_n-\one\one^\top/n\) and \(\one=(1,\ldots,1)^\top\).

This also explains how to realize any \(v\in B_2\) when all unit
vectors are available in \eqref{eq:def_meas}. Choose \(k\ge0\) so that
\(w=v+k\one\) has unit norm. Measuring along \(w\) and subtracting
\(k\dd t\) from the output gives drift \(v_i\) under \(H=i\) and
leaves the noise variance rate equal to one.

The following conditions ensure that an action maximizing \(\|{\mathsf{P}}v\|_2\)
can single out any chosen channel while giving all its rivals the same drift.
\begin{definition}[Eligible action set]\label{def:eligible}
An action set \(\mathcal A\) is \emph{eligible} if
\begin{enumerate}[label=\textup{(\roman*)}]
\item \(Q\mathcal A=\mathcal A\) for every permutation matrix \(Q\);
\item some \(v^\star\in\operatorname*{arg\,max}_{v\in\mathcal A}\|{\mathsf{P}}v\|_2\)
      satisfies \(v^\star_1\ne v^\star_2=\cdots=v^\star_n\).
\end{enumerate}
\end{definition}
By condition~\textup{(ii)}, a maximizing action has the form
\(v^\star=v^\star_2\one+\mathsf{g} e_1\), where
\(\mathsf{g}\coloneqq v^\star_1-v^\star_2\). After subtracting the common rival drift
\(v^\star_2\), the observation has drift \(\mathsf{g}\) if \(H=1\) and zero
otherwise. By Brownian scaling, using \(v^\star\) for time \(t\) is
equivalent to observing channel \(1\) alone for time \(\mathsf{g}^2t\).
By condition~\textup{(i)}, permuting the coordinates gives a maximizing
action \(a_\star^{(i)}=v^\star_2\one+\mathsf{g} e_i\) with the same time
multiplier for any channel \(i\).

Since \({\mathsf{P}}v^\star=\mathsf{g}{\mathsf{P}}e_1\), the time multiplier equals
\(\mathsf{g}^2 = \|{\mathsf{P}}v^\star\|_2^2/\|{\mathsf{P}}e_1\|_2^2\). This motivates the \emph{speed of an action set} relative to channel selection. For any action set, define
\begin{equation}\label{eq:measurement-speed}
  {\mathsf{s}}_{\mathcal A}
  \coloneqq \frac{\max_{v\in\mathcal A}\|{\mathsf{P}}v\|_2^2}{\|{\mathsf{P}}e_1\|_2^2}
  = \frac{n}{n-1}\max_{v\in\mathcal A}\|{\mathsf{P}}v\|_2^2.
\end{equation}




\emph{Channel selection.} For the action set \(\mathcal A_{\rm ch}=\{e_1,\ldots,e_n\}\), the receiver observes one channel at a time. The speed in \eqref{eq:measurement-speed} is \({\mathsf{s}}_{\rm ch}=1\).

\emph{Linear measurements.} For \(\mathcal A_{\rm lin}=B_2\), the receiver can choose any unit vector \(a_t\) and observe the linear combination \(\sum_{j=1}^n a_{t,j}\dd X_{t,j}\) of the channel increments in \eqref{eq:def_meas}.
Since \({\mathsf{P}}\) is an orthogonal projection, every feasible action \(v\) satisfies \(\|{\mathsf{P}}v\|_2\le\|v\|_2\le1\).
To measure the difference between channel \(i\) and the average of its rivals, use the unit vector
\begin{equation}\label{eq:contrast}
 a^{(i)}={\frac{\mathsf{P}e_i}{\|\mathsf{P}e_i\|_2}}=\sqrt{\frac n{n-1}}\left(e_i-\frac1n\one\right).
\end{equation}
The coordinates of \(a^{(i)}\) in \eqref{eq:contrast} sum to zero, so \({\mathsf{P}}a^{(i)}=a^{(i)}\) and \(\|{\mathsf{P}}a^{(i)}\|_2=1\).
Thus \eqref{eq:measurement-speed} gives \({\mathsf{s}}_{\rm lin}=n/(n-1)\), the largest speed attainable by any feasible action set.

For a uniform prior and an eligible action set, dividing the mean time
under channel selection by \({\mathsf{s}}_{\mathcal A}\) gives the minimum mean
time at every {target confidence}. Appendix~\ref{app:measurement-budgets}
shows that requiring nonnegative coefficients eliminates the speedup.
It also gives an eight-channel example in which the action set is
permutation invariant, yet no single factor rescales the entire curve.

\subsection{Performance criteria}\label{sec:level-law}
A \emph{posterior loss} is a function \(G\) on the probability simplex
\(\Delta_{n-1}\) that assigns a loss \({G(p)}\) to each posterior
distribution \({p}\) of the signal location \(H\). We evaluate a policy
\(\pi=(a,\tau)\) by its {mean time} \(\E_p^\pi\tau\) and its loss
\(G({P_\tau})\) at stopping.

\phantomsection\label{sec:loss-examples}
Examples of posterior losses include:
\begin{itemize}
\item \emph{Channel identification.} Declaring channel \(i\) gives
conditional error probability \(1-{P_{\tau,i}}\). The maximum a posteriori
(MAP) rule declares a most likely channel, giving the posterior loss
\begin{equation}\label{eq:map-loss}
 G(p)=1-\max_i p_i.
\end{equation}
The average loss \(\E_p^\pi G({P_\tau})\) {is the average MAP error}.

\item \emph{Identification with erasure.} The receiver may stop without
declaring a channel at a cost \(0<\rho<1-1/n\). Choosing the smaller
of this cost and the MAP error gives
\(G_\rho(p)=\min\{\rho,1-\max_i p_i\}\).

\item \emph{Log loss.} The receiver reports a probability vector
\(d\in\Delta_{n-1}\) and incurs loss \(-\log d_i\) if \(H=i\),
with \(-\log 0=+\infty\). We use natural logarithms throughout.
Given posterior \(p\), the expected log loss is
\(\mathsf H(p)+D(p\|d)\)~\cite[Ch.~2]{CT}. Reporting \(p\) minimizes
this loss, giving the Shannon entropy
\(G(p)=\mathsf H(p)\coloneqq-\sum_i p_i\log p_i\), with \(0\log0=0\).

\item \emph{R\'enyi entropy.} More generally, for \(0<\alpha<\infty\),
\(\alpha\ne1\), we take
\(G(p)=\mathsf H_\alpha(p)\coloneqq\frac{1}{1-\alpha}\log\sum_i p_i^\alpha\).
The limits at orders one and infinity give Shannon entropy and
min-entropy \(-\log\max_i p_i\), respectively.
\end{itemize}
For a given posterior loss \(G\), let \(\Pi\) denote the policies with finite {mean time} and integrable \(G({P_\tau})\).

We minimize {mean time} subject to a bound
\(h\) on the posterior loss at stopping. We may require the bound to hold
\emph{on average} or \emph{per realization}. A realization at stopping consists of
the receiver's random seed \(\xi\) and its observations up to stopping,
as in Section~\ref{sec:policy-information}. For the {per-realization loss constraint},
we use the subscript \(\mathrm{a.s.}\) to indicate that the bound must hold
\emph{almost surely} under \(\Pp_p^\pi\).
The respective minimum {mean times} are
\begin{equation}\label{eq:prescribed-loss}
 \begin{aligned}
 M_G^\star(h)&\coloneqq\inf_{\pi\in\Pi:\,\E_p^\pi G({P_\tau})\le h}\E_p^\pi\tau,\\
 M_{G,\mathrm{a.s.}}^\star(h)&\coloneqq\inf_{\pi\in\Pi:\,G({P_\tau})\le h\ {\rm a.s.}}\E_p^\pi\tau .
 \end{aligned}
\end{equation}
The {per-realization loss constraint} implies the {average loss constraint}, so
\(M_G^\star(h)\le M_{G,\mathrm{a.s.}}^\star(h)\).
We omit the subscript \(G\) when the loss is clear from the context.

For channel selection, Zigangirov~\cite{Zig}
required the probability of a wrong declaration to be at most \(h\)
under each possible signal location. Allowing the receiver to make any
\(\mathcal F_\tau\)-measurable channel declaration \(\widehat H\), we
minimize the worst-channel {mean time},
\[
 M_{\rm mm}^\star(h)\coloneqq
 \inf_{\pi,\widehat H:\,\max_i\Pp_{e_i}^\pi(\widehat H\ne i)\le h}
 \max_i\E_{e_i}^\pi\tau,
\]
where the subscript \(e_i\) means that the same receiver is evaluated
conditional on \(H=i\).

For the {posterior MAP error} \(G(p)=1-\max_i p_i\), we write \(M^\star(h)\) and \(M_{\mathrm{a.s.}}^\star(h)\) for \(M_G^\star(h)\) and \(M_{G,\mathrm{a.s.}}^\star(h)\), respectively.
Under the uniform prior, \(M_{\rm mm}^\star(h)=M^\star(h)\) whenever the action set is invariant under channel permutations.
Indeed, averaging the conditional errors and durations and using the
optimality of the MAP declaration gives \(M^\star(h)\le M_{\rm mm}^\star(h)\).
Conversely, take a policy {meeting the average MAP error constraint}, apply a
uniformly random permutation to the channels before observing, and undo the
permutation on the MAP declaration. For each true channel, the resulting
error probability and {mean time} equal the original uniform-prior
averages.

\section{Main results}\label{sec:main}
{We establish FTL optimality for channel identification
from the uniform prior, determine the minimum expected log loss under a
mean-time budget from that same prior, and solve the time-penalized Bayes
problem for three channels with an arbitrary full-support prior.}

\subsection{Channel identification under a uniform prior}\label{sec:uniform-curve}
Follow-the-leader (FTL) is {an observation rule} that always observes a \emph{leader}, a channel with the largest current posterior probability. For a prescribed error bound \(h\), the FTL policy stops when a channel's posterior probability first reaches \(1-h\) and declares that channel. {The \emph{target confidence} \(1-h\) lies in} \([1/n,1)\). {Under channel selection, where \(\mathcal A=\mathcal A_{\rm ch}\), {the mean hitting time of ideal FTL} from the uniform prior} is given by~\cite{PR,Zig}
\begin{equation}\label{eq:Mclosed}
 \MFTL(h)
 =2\left[
 (n-2)\left(1-\frac{nh}{n-1}\right)
 +(1-2h)\log\frac{(n-1)(1-h)}{h}
 \right].
\end{equation}

{Our main theorem establishes that, from the uniform prior, the ideal FTL mean time \(M^{\mathrm{FTL}}(h)\) divided by the speed \(\mathsf{s}\) is optimal for every eligible action set, even when the error bound \(h\) is imposed only on average.}
\begin{theorem}[Optimality of FTL under a uniform prior]\label{thm:uniform}
Consider channel identification with a uniform prior and an eligible action set of speed \({\mathsf{s}}\). For \(n\ge2\) and \(0<h\le 1-1/n\),
\begin{equation}\label{eq:uniform-mean-time}
 M^\star(h)=M_{\mathrm{a.s.}}^\star(h)
 =\frac{\MFTL(h)}{{\mathsf{s}}}.
\end{equation}
\end{theorem}

{For the posterior MAP error in~\eqref{eq:map-loss}, the per-realization MAP error constraint in}
\eqref{eq:prescribed-loss} requires \(Q_\tau\ge1-h\) almost surely,
{whereas the average MAP error constraint requires only} \(\E_u^\pi Q_\tau\ge1-h\).
Theorem~\ref{thm:uniform} shows that relaxing the bound to hold only
on average does not reduce the minimum mean time. For log loss, the
relaxation can strictly reduce it, as shown in
Section~\ref{sec:shannon-results}. Since channel selection is invariant
under permutations, \(M_{\rm mm}^\star(h)=M^\star(h)\) under the uniform
prior by Section~\ref{sec:level-law}. The theorem thus recovers
Zigangirov's minimax formula for channel selection~\cite[eq.~(2)]{Zig}.

Theorem~\ref{thm:uniform} holds for any eligible action set. In the standard channel selection setup, the action for leader \(i\) is \(a_t=e_i\), and the speed in \eqref{eq:uniform-mean-time} is \({\mathsf{s}}=1\). However, changing the action set can change the speed and the action taken for a given leader. For example, when \(\mathcal A=B_2\) and channel \(i\) is the leader, the receiver uses \(a_t={\mathsf{P}}e_i/\|{\mathsf{P}}e_i\|_2\) as its action (see \eqref{eq:contrast}), and the speed is \({\mathsf{s}}=n/(n-1)\).

Section~\ref{sec:uniform-attainment} proves the direct part of Theorem~\ref{thm:uniform} using an approximation to ideal FTL called \emph{\(\delta\)-FTL}. The receiver selects a leader and uses its corresponding action until any channel's posterior probability reaches {the target confidence \(1-h\)} or until the selected channel's posterior probability falls to the switching threshold \(1/n-\delta\). If the switching threshold is reached first, the receiver selects a new leader and repeats the rule. {If the target confidence is reached}, the receiver stops and declares a channel attaining it. {The mean hitting time of \(\delta\)-FTL} converges to the optimal value in \eqref{eq:uniform-mean-time} as \(\delta\downarrow0\). For the converse, Section~\ref{sec:uniform-converse} uses the posterior GM to show that every policy with {average MAP error} at most \(h\) has {mean time} at least this large.

One can also reverse the roles of loss and time in~\eqref{eq:prescribed-loss}.
For a posterior loss \(G\) and a mean-time budget \(m\ge0\), the minimum
average loss is
\begin{equation}\label{eq:budget-value}
 L_G^\star(m)\coloneqq\inf_{\pi\in\Pi:\,\E_p^\pi\tau\le m}\E_p^\pi G({P_\tau}).
\end{equation}
As with the prescribed-loss criteria, we omit the subscript \(G\) for MAP
error and write \(L^\star(m)\) for \(L_G^\star(m)\).
For \(m>0\) and finite \(G(p)\), we have
\(L_G^\star(m)=\inf\{h:M_G^\star(h)\le m\}\).
Indeed, if \(M_G^\star(h)\le m\), a policy meeting the loss bound
can be chosen with {mean time} at most \(m+\varepsilon\).
Running it with probability \(m/(m+\varepsilon)\) and stopping
immediately otherwise meets the budget and gives average loss at most
\(h+o(1)\) as \(\varepsilon\downarrow0\).

{Alternatively, we can assign a cost \(c>0\) per unit time.} The optimal time-penalized Bayes risk is
\begin{equation}\label{eq:value}
 J_c^\star(p)\coloneqq\inf_{\pi\in\Pi}\E_p^\pi[G({P_\tau})+c\tau]
 =\inf_h\{h+cM_G^\star(h)\}.
\end{equation}
The last equality follows by grouping policies by their average loss.
Each policy of average loss \(h\) has {mean time} at least
\(M_G^\star(h)\), and policies meeting the loss bound \(h\) approach
this time whenever it is finite. We keep \(p\) explicit because
Section~\ref{n3:policy} evaluates \eqref{eq:value} for three channels
with an {arbitrary full-support prior}.
{This time-penalized} Bayes risk has been used for channel identification~\cite{Zig} and in related diffusion search problems~\cite{LS, BK}.

\begin{corollary}[{Minimum average MAP error and time-penalized Bayes risk}]\label{cor:id-budget-price}
Under the assumptions of Theorem~\ref{thm:uniform}, the minimum {average MAP error} for a mean-time budget \(m\ge0\) is
\[
 L^\star(m)=\bigl(\MFTL\bigr)^{-1}({\mathsf{s}} m).
\]
For \(c>0\), the optimal {time-penalized Bayes risk} under the uniform prior \(u\coloneqq(1/n,\ldots,1/n)\) is
\begin{equation}\label{eq:uniformvalue}
 J_c^\star(u)={h_c}+\frac{c}{{\mathsf{s}}}\MFTL({h_c}),
\end{equation}
{where \(h_c\in(0,1-1/n)\) is the unique solution of
\(-c\bigl(\MFTL\bigr)'(h_c)=\mathsf{s}\).} 
\end{corollary}

The corresponding target confidence is
\(b_c\coloneqq1-h_c\). For channel selection, this agrees with~\cite[eq.~(3)]{Zig}.

\begin{proof}[Proof of Corollary~\ref{cor:id-budget-price}]
By \eqref{eq:Mclosed}, \(\MFTL(\cdot)\) decreases continuously from infinity to zero as \(h\) increases from \(0\) to \(1-1/n\). The inversion following \eqref{eq:budget-value}, applied to \eqref{eq:uniform-mean-time}, gives \(L^\star(m)=(\MFTL)^{-1}({\mathsf{s}} m)\) for \(m>0\). At \(m=0\), immediate declaration gives error \(1-1/n\).

For the {time-penalized Bayes risk} in \eqref{eq:value}, immediate declaration rules out any improvement from \(h>1-1/n\), and \(\MFTL(h)\to\infty\) as \(h\downarrow0\) rules out zero error in finite mean time. Thus
\[
 J_c^\star(u)=\inf_{0<h\le1-1/n}\{h+(c/{\mathsf{s}})\MFTL(h)\}.
\]
Differentiating \eqref{eq:Mclosed} gives \((\MFTL)''(h)=2/[h^2(1-h)^2]\) and \((\MFTL)'(1-1/n)=0\). Since \((\MFTL)'(h)\to-\infty\) as \(h\downarrow0\), the unique minimizer \({h_c}\) satisfies \(-c(\MFTL)'({h_c})={\mathsf{s}}\). Substitution gives \eqref{eq:uniformvalue}.
\end{proof}


\begingroup
\begin{remark}[Speedup of linear measurements over channel selection]
By Brownian rescaling, the actions \(a^{(i)}\) in Section~\ref{sec:model}
reproduce the channel-selection experiment in \(1/\mathsf{s}_{\rm lin}\)
of the channel-selection observation time, where \(\mathsf{s}_{\rm lin}=n/(n-1)\).
Theorem~\ref{thm:uniform} shows that this speedup is optimal from the
uniform prior. At the same MAP error bound, the minimum mean time over all
unit-norm linear measurements is \((n-1)/n\) times the minimum under
channel selection. Consequently, Corollary~\ref{cor:id-budget-price} shows that charging \(\mathsf{s}_{\rm lin}c\) per
unit time under linear measurements gives the same optimal {time-penalized Bayes risk} as
charging \(c\) per unit time under channel selection.
\end{remark}
\endgroup

\subsection{Uniform prior: Shannon information}\label{sec:shannon-results}
\phantomsection\label{pf:shannon-specialization}

In this subsection, we consider log loss, for which the posterior loss is the Shannon entropy \(\mathsf H(P_\tau)\), as shown in Section~\ref{sec:level-law}. Given a mean-time budget \(m\), we seek the minimum expected log loss \(L_{\mathsf H}^\star(m)\) in \eqref{eq:budget-value} under the uniform prior.

For MAP error, a fixed target confidence is optimal for every mean-time budget by Corollary~\ref{cor:id-budget-price}. For log loss, however, the receiver can sometimes achieve a smaller expected loss under the same budget by randomizing the target confidence. The following theorem characterizes when such randomization is beneficial.
\begin{theorem}[Minimum expected log loss]\label{thm:mi}
Consider a uniform prior and an eligible action set of speed \({\mathsf{s}}\). Let
\begin{equation}\label{eq:shannon-parameters}
 h_m\coloneqq\bigl(\MFTL\bigr)^{-1}({\mathsf{s}} m),
 \qquad m_\dagger\coloneqq\frac{\MFTL(1/n)}{{\mathsf{s}}}.
\end{equation}
For \(m\ge0\), the minimum expected log loss in \eqref{eq:budget-value} is
\begin{equation}\label{eq:shannon-loss}
 L_{{\mathsf H}}^\star(m)=
 \begin{cases}
 \displaystyle\log n-\frac{m}{m_\dagger}\frac{n-2}{n}\log(n-1),
    & 0\le m<m_\dagger,\\[5pt]
 \mathsf H_n(h_m), & m\ge m_\dagger,
 \end{cases}
\end{equation}
where
\begin{equation}\label{eq:entropy-error}
 \mathsf H_n(h)\coloneqq -(1-h)\log(1-h)-h\log\frac{h}{n-1},
 \qquad 0<h\le 1-1/n,
\end{equation}
is the entropy of a posterior with leading probability \(1-h\) and equally likely rivals.
\end{theorem}
The case \(m\ge m_\dagger\) in~\eqref{eq:shannon-loss} corresponds
to ideal FTL with a fixed target confidence \(1-h_m\).
By~\eqref{eq:shannon-parameters}, the mean hitting time is \(m\).
At stopping, each rival has posterior probability \(h_m/(n-1)\),
giving posterior entropy \(\mathsf H_n(h_m)\)
by~\eqref{eq:entropy-error}. For \(0\le m<m_\dagger\), the optimal
limiting policy runs ideal FTL to confidence \(1-1/n\) with
probability \(m/m_\dagger\) and stops immediately otherwise.
Since reaching this confidence takes mean time \(m_\dagger\),
the resulting mean time is~\(m\). For \(n=2\), \(m_\dagger=0\),
so a fixed target confidence is optimal for every budget.

For \(0<m<m_\dagger\), randomizing the target confidence yields
a strictly lower expected log loss than any fixed target under
the same mean-time budget. Equivalently, in terms of the prescribed
loss problem in~\eqref{eq:prescribed-loss}, for \(n>2\) and
\(\mathsf H_n(1/n)<h<\log n\),
\begin{equation}\label{eq:shannon-loss-comparison}
 M_{\mathsf H}^\star(h)<M_{\mathsf H,\mathrm{a.s.}}^\star(h),
\end{equation}
whereas for MAP error, Theorem~\ref{thm:uniform} gives
\(M^\star(h)=M_{\mathrm{a.s.}}^\star(h)\).
\hyperref[sec:entropy-thresholds]{Section~\ref*{sec:losses}}
proves Theorem~\ref{thm:mi} and
derives~\eqref{eq:shannon-loss-comparison}.

\begin{figure}[!ht]
\centering
\setlength{\fboxsep}{3pt}
\setlength{\fboxrule}{0.45pt}
\includegraphics[width=0.58\linewidth]{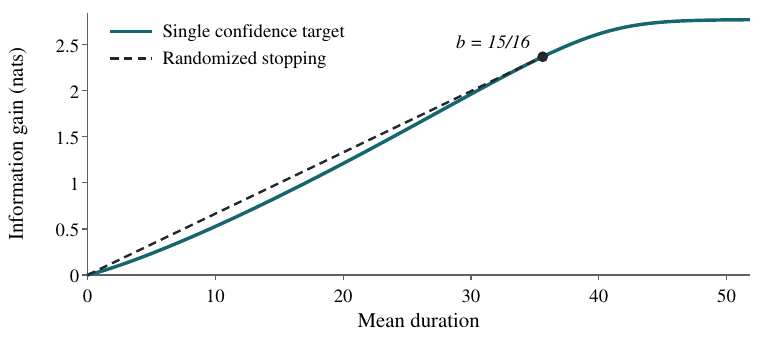}
\caption{Expected information gain for \(n=16\) under channel selection (\({\mathsf{s}}=1\)). The dot marks {the target confidence \(15/16\), corresponding to a posterior MAP error of \(1/16\) along a one-leader ray}. For \(m<m_\dagger\), randomizing between immediate stopping and running FTL to this target gives the dashed segment. For \(m\ge m_\dagger\), the solid curve gives the optimal gain.}\label{fig:shannon-frontier}
\end{figure}

Minimizing the expected log loss is also equivalent to maximizing
the expected information gain. Under the uniform prior, this gain
is the mutual information between the signal channel \(H\) and
the posterior at stopping \(P_\tau\)~\cite{Lindley},
\begin{equation}\label{eq:information-gain}
 I(H;P_\tau)=\log n-\E_u^\pi\mathsf H(P_\tau).
\end{equation}
The maximum expected information gain is therefore
\(\log n-L_{\mathsf H}^\star(m)\).
Figure~\ref{fig:shannon-frontier} illustrates this result.
The solid curve gives the gain \(\log n-\mathsf H_n(h_m)\)
from ideal FTL with target confidence \(1-h_m\).
The dashed segment gives the larger expected gain from
randomization for \(0<m<m_\dagger\).

\subsection[Three channels under a non-uniform prior]{Three channels under a full-support prior}\label{n3:policy}
We consider here the problem of channel identification with three channels ($n=3$), but with an arbitrary positive prior. For the posterior MAP error \(G(p)=1-\max_i p_i\) in~\eqref{eq:map-loss}, the optimal {time-penalized Bayes risk} in~\eqref{eq:value} is
\begin{equation}\label{n3:value-definition}
 J_c^\star(p)=\inf_{\pi\in\Pi}\E_p^\pi\bigl[1-Q_\tau+c\tau\bigr].
\end{equation}

We show here that when the prior is not uniform, FTL may be non-optimal in the channel selection setup. In particular, the limiting optimal policy is to choose the leader or the runner-up channels whenever scanning occurs.
To present the optimal policy, we order the posterior as \(p_{(1)}\ge p_{(2)}\ge p_{(3)}>0\), where parentheses indicate rank, and set
\begin{equation}\label{n3:posterior-ratios}
 x:=\frac{p_{(1)}}{p_{(3)}},\qquad
 y:=\frac{p_{(2)}}{p_{(3)}},\qquad x\ge y\ge1.
\end{equation}
A \emph{runner-up} is a channel ranked second by posterior probability, counting ties.
For the given cost \(c\) per unit time, \(H_L\) and \(H_R\) define two boundary
functions (see \eqref{n3:leader-ode}--\eqref{n3:runner-asymptote}).
The curves \(x=H_L(y)\) and \(y=H_R(x)\) intersect at a unique point
\((x_*,y_*)\), so \(x_*=H_L(y_*)\) and \(y_*=H_R(x_*)\). Ties are resolved according to the channel labels. 

\begin{figure}[H]
 \centering
 \begingroup
 \setlength{\unitlength}{.61\linewidth}
 \begin{picture}(1,.49138)
  \put(0,0){\includegraphics[width=\unitlength]{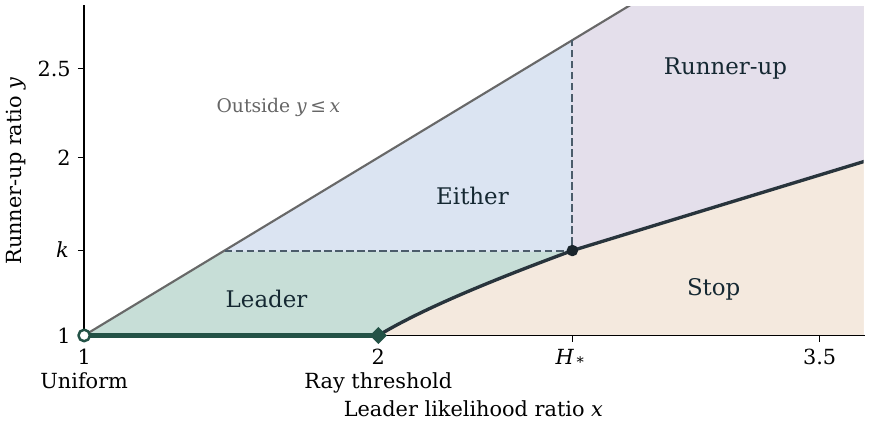}}
  \put(.633,.062){\color{white}\rule{.050\unitlength}{.036\unitlength}}
  \put(.658,.080){\makebox(0,0){\scriptsize \(x_*\)}}
  \put(.056,.184){\color{white}\rule{.030\unitlength}{.040\unitlength}}
  \put(.071,.204){\makebox(0,0){\scriptsize \(y_*\)}}
  \put(.505,.178){\makebox(0,0){\scriptsize \(H_L\)}}
  \put(.850,.317){\makebox(0,0){\scriptsize \(H_R\)}}
 \end{picture}
 \endgroup
 \caption{Three-channel stopping and observation regions at
 \(c=(3+4\log2)^{-1}\). Equation~\eqref{n3:leader-seed} gives \(H_L(1)=2\),
 corresponding to posterior \((1/2,1/4,1/4)\) on the equal-rivals edge.
 The solid boundaries \(x=H_L(y)\) and \(y=H_R(x)\) separate stopping
 from continuation. Here \(L\) denotes leader and \(R\) runner-up. The dashed
 lines bound the indifference region. The three-channel policy
 \(\pi_{{\varepsilon}}\) observes a leader in the interior of that region.}
 \label{n3:regions}
\end{figure}

Figure~\ref{n3:regions} illustrates the stopping boundaries,
the channel to observe, and the region in which either channel is
optimal for a particular value of \(c\). {In the continuation region, the policy below uses the intersection coordinate \(x_*\) to choose between observing the leader and observing the runner-up.}

\noindent\textbf{Three-channel scanning policy.}
Fix a switching margin \({\varepsilon}>0\).
The policy \(\pi_{{\varepsilon}}\) uses the leader
observation rule for \(x<x_*\) and the runner-up observation rule for
\(x\ge x_*\).
\begin{itemize}
\item \textbf{Leader observation (\(x<x_*\)).}
Observe the leader \(i\). Whenever
\({P_{t,j}}=(1+{\varepsilon}){P_{t,i}}\) for some \(j\ne i\),
switch to channel \(j\) and set \(i\leftarrow j\).
Continue until \(x\) reaches \(x_*\).

\item \textbf{Runner-up observation (\(x\ge x_*\)).}
Let \(i\) be the runner-up and \(j\) the leader.
Observe channel \(i\) until \({P_{t,i}}=(1+{\varepsilon}){P_{t,j}}\),
then interchange \(i\) and \(j\) and repeat.
\end{itemize}

In either case, stop the first time
\begin{equation}\label{n3:stopping-rule}
 \begin{cases}
 x\ge H_L(y), & x<x_*,\\
 y\le H_R(x), & x\ge x_*,
 \end{cases}
\end{equation}
and declare the leader. 

\begin{theorem}[Optimal scanning for three channels]\label{n3:optimality}
The optimal {time-penalized Bayes risk} \eqref{n3:value-definition} under channel selection {for any full-support three-channel prior} \(p\) and \(c>0\) is
\begin{equation}\label{n3:optimal-value}
 J_c^\star(p)=\widehat E(p)-c\Psi_3(p),
\end{equation}
where \(\widehat E\) and \(\Psi_3\) are defined in
\eqref{n3:restore} and \eqref{n3:potential}, respectively.
The time-penalized Bayes risk of
\(\pi_{{\varepsilon}}\) converges to \(J_c^\star(p)\)
as \({\varepsilon}\downarrow0\).
\end{theorem}
Section~\ref{n3:section} proves the theorem by solving the
Hamilton--Jacobi--Bellman (HJB) equation in likelihood coordinates.
The solution gives the optimal Bayes risk and determines when to
stop and which channel to observe while continuing.
The same Bellman formulation applies to arbitrary \(n\), although
we leave its explicit solution for \(n\ge4\) to future work.
Interestingly, numerical simulation suggest that for \(n\le8\),
it suffices to observe either a leader or a runner-up, whereas
for \(n=9\), observing a channel with a lower posterior probability
may be strictly preferable to observing either of them.

\section{Mathematical preliminaries: posterior dynamics and GM}\label{sec:math-preliminaries}
We first describe how an observation updates the posterior. We then express
{the ideal FTL mean time as a function of the posterior GM} and
compare posteriors at the same GM level. 

\subsection{Posterior dynamics and the innovation}\label{sec:innovations}
We derive the posterior dynamics in terms of the \emph{innovation}, the difference
between the observation \(Y_t\) and the receiver's accumulated drift prediction.
{Fix a policy \(\pi=(a,\tau)\).} Let
\[
 \bar\mu_t\coloneqq\E_p^\pi[\mu_{t,H}\mid\mathcal F_t]
 =\sum_i {P_{t,i}}\mu_{t,i}={P_t}\cdot a_t
\]
be the receiver's predicted observation drift. Define the innovation of the
observation model~\cite[Ch.~3]{BC} by
\[
 \widebar{W}_0=0,\qquad
 \dd\widebar{W}_t\coloneqq \dd Y_t-\bar\mu_t\dd t.
\]
Since \(Y_0=0\), integrating gives
\begin{align}\label{eq:def_innovation}
 \widebar{W}_t=Y_t-\int_0^t\bar\mu_s\dd s.
\end{align}
At time \(t\), the receiver knows its chosen action \(a_t\) and hence the drift
\(\mu_{t,i}\) under each hypothesis \(H=i\). The true drift \(\mu_{t,H}\) depends
on the unknown signal channel. The receiver predicts it by weighting each
possible drift by its posterior probability. For example, when observing
channel \(i\) alone, the true drift is \(\one_{\{H=i\}}\) and the predicted
drift is \({P_{t,i}}\). The innovation is the
observation record minus the accumulated drift prediction.

Its increments have conditional mean zero in the receiver's filtration
by the tower property applied to the drift prediction. By the observation model~\eqref{eq:model},
\(\widebar{W}-W_t\) is a time integral. Since this difference has finite variation, the quadratic variations satisfy \([\widebar{W}]_t=[W]_t=t\). L\'evy's martingale
characterization~\cite[Sec.~3.3.B]{KS} makes the innovation Brownian
under the prior mixture. The following lemma gives the posterior update in terms of the innovation.

\begin{lemma}[Posterior dynamics]\label{lem:filter-explicit}
Let \({P_t}\) be the posterior given the receiver’s information \(\mathcal F_t\), \(a_t\) its action at time \(t\), and \(\widebar{W}_t\) the innovation defined in \eqref{eq:def_innovation}. {Under \(\mathbb P_p^\pi\)}, the posterior satisfies
\begin{equation}\label{eq:filter}
 \dd {P_t}=C({P_t})a_t\dd\widebar{W}_t,
\end{equation}
where
\(
 C(p)\coloneqq\diag(p)-pp^\top.
\)
\end{lemma}
The posterior probability of channel $i$ therefore satisfies \(\dd {P_{t,i}}={P_{t,i}}(\mu_{t,i}-\bar\mu_t)\dd\widebar{W}_t\). A positive innovation increment \(\mathrm d\overline W_t>0\) increases \(P_{t,i}\) when \(P_{t,i}>0\) and \(\mu_{t,i}>\bar\mu_t\). In other words, channel \(i\) gains probability when the drift under \(H=i\) exceeds the receiver’s predicted drift \(\bar\mu_t=\sum_j P_{t,j}\mu_{t,j}\). The same scalar innovation updates all channel probabilities. Imagine running the same policy with all signals switched off. This gives a common reference law for the likelihoods. Bayes' rule converts those likelihoods into posterior probabilities. Appendix~\ref{app:observation-details} gives the likelihood formulas and proves Lemma~\ref{lem:filter-explicit}.

The identity \(C(p)\one=0\) verifies directly the invariance under a common drift used in Section~\ref{sec:eligible}. Since \(\one^\top C(p)a=0\), each posterior update preserves \(\sum_i p_i=1\).

\begingroup
The posterior update gives
the following dynamics of the posterior GM \(Z_t=z({P_t})=(\prod_{i=1}^n {P_{t,i}})^{1/n}\).

\begin{lemma}[Posterior GM dynamics]\label{lem:posterior-gm-dynamics}
Fix a policy \(\pi=(a,\tau)\) and {a full-support prior \(p\)}.
Under \(\mathbb P_p^\pi\), the posterior GM \(Z_t=z({P_t})\) satisfies
\begin{equation}\label{eq:posterior-gm-dynamics}
 \dd Z_t=-\frac{Z_t\|{\mathsf{P}}a_t\|_2^2}{2n}\dd t
         -Z_t({P_t}\cdot {\mathsf{P}}a_t)\dd\widebar{W}_t.
\end{equation}
\end{lemma}
\hyperref[pf:posterior-gm-dynamics]{Appendix~\ref*{app:observation-details}}
presents the proof of Lemma \ref{lem:posterior-gm-dynamics} based on the posterior update \eqref{eq:filter}.
\par
\endgroup

\subsection[The ideal FTL mean time in terms of confidence and GM]{The {ideal FTL mean time} in terms of confidence and GM}\label{sec:ftl-mean-time}

The formula in \eqref{eq:Mclosed} gives the mean time ideal FTL needs to reach target confidence $1-h$ from the uniform prior under channel selection. In this section, we express \(\MFTL\) in terms of the posterior GM \(Z_t\) to compare the mean times different policies need to reach the same GM level.
{When the leader’s rivals are equally likely, specifying either the target confidence or the target GM level uniquely determines the other.}

\begin{definition}[One-leader posterior]\label{def:one-leader}
Let \(q_0\coloneqq1/n\) denote the minimal confidence, {attained at the uniform posterior}. For \(q_0\le q<1\) and some channel \(i\), let \(p^{q,i}\in\Delta_{n-1}\) assign probability \(q\) to \(i\) and \((1-q)/(n-1)\) to each rival. For fixed \(i\) {these posteriors form the} \emph{one-leader ray} from \(u\) toward \(e_i\). The leader is unique for \(q>q_0\), and all rays meet at \(p^{q_0,i}=u\).
\end{definition} 

Starting at \(p^{q,i}\) with \(q>q_0\), observing channel \(i\) keeps
the rivals equally likely. Until the leader's probability returns to
\(q_0\), the MAP confidence \(Q_t\) satisfies
\(\dd Q_t=Q_t(1-Q_t)\dd\widebar{W}_t\) by~\eqref{eq:filter}.
At \(q_0\) all channels tie. {In the ideal FTL process from the uniform prior,}
a different channel may lead on the next rise, but the posterior stays
on the union of the rays~\cite{ERZ}.

{To compute {the drift of the ideal FTL mean-time curve along a one-leader ray and extend this curve} to the switching threshold below \(q_0\) for the \(\delta\)-FTL observation rule, we write the known ideal FTL mean time in \eqref{eq:Mclosed} as a function of target confidence, \(F(q)=\MFTL(1-q)\).}
Differentiating twice gives
\begin{equation}\label{eq:time-curvature}
 F(q_0)=F'(q_0)=0,\qquad F''(q)=\frac{2}{q^2(1-q)^2}.
\end{equation}
Integrating back from \(q_0\) gives
\begin{equation}\label{eq:M}
 F(q)=2\int_{q_0}^{q}\frac{q-s}{s^2(1-s)^2}\dd s .
\end{equation}
{Thus the curvature of \(F\)} is twice the reciprocal of the
confidence variance rate. In particular, It\^o's formula gives
\(F(Q_t)\) drift one while the receiver observes the leader on a ray.
For the switching argument in Section~\ref{sec:uniform-attainment},
we also use \eqref{eq:M} for \(0<q<q_0\). There it defines a
nonnegative extension of \(F\), with the integration limits reversed
and the numerator replaced by \(s-q\). Only \(q\ge q_0\) represents
a target confidence. 

\begin{remark}[Reflection at the {uniform posterior}]\label{rem:reflection}
One can interpret \(F(q)\) using a scalar diffusion with variance
rate \(q^2(1-q)^2\), zero drift in the interior, and reflection at
\(q_0\). The condition \(F'(q_0)=0\) makes the reflection term vanish
in It\^o's formula. The mean time from \(q\) to \(b\ge q\) is then
\(F(b)-F(q)\), as in the standard first-passage formula
of~\cite[Sec.~5.2.7, eq.~(5.2.160)]{Gardiner}. Our proof uses
\eqref{eq:time-curvature} directly and handles ties by an explicit
switching rule.
\end{remark}

{The function \(F\) gives the ideal FTL mean time in terms of target confidence. We now express the same mean time in terms of a target GM level. On a one-leader ray, the posterior GM \(Z_t=z(P_t)\) is determined by the confidence \(Q_t\) through}
\begin{equation}\label{eq:ray-gm}
  Z_t=\zeta(Q_t)\quad\text{on the rays},\qquad
  \zeta(q)=z(p^{q,i})=\left[q\left(\frac{1-q}{n-1}\right)^{n-1}\right]^{1/n}.
\end{equation}

\begin{figure}[H]
\centering
\includegraphics[width=.88\linewidth]{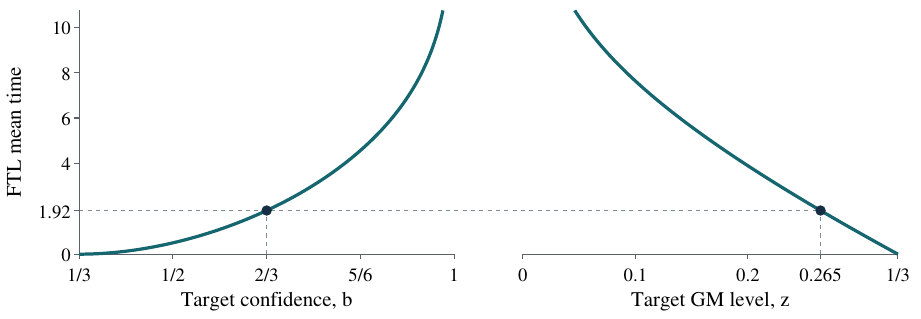}
\caption{Ideal FTL mean time from the uniform prior under channel selection
for \(n=3\). The left panel plots \(\MFTL(1-b)\) against target confidence
\(b\). The right panel shows the same mean time \(\mathcal H(z)\) as a
strictly convex function of the {target GM level} \(z=\zeta(b)\).
{Both dots correspond to a one-leader posterior}, with confidence \(2/3\),
GM \((1/54)^{1/3}\), and mean time
\(\MFTL(1/3)\approx 1.92\). Figure~\ref{fig:level} shows the corresponding GM surface.}
\label{fig:ftl-time-label}
\end{figure}

On \([q_0,1)\), \(\zeta\) decreases strictly from \(z_0=z(u)=1/n\)
to zero as \(q\uparrow1\). Hence along the rays, reaching confidence
\(b\) for the first time is equivalent to first reaching GM level
\(\zeta(b)\). We assign to each GM level \(z\) the mean time ideal FTL
takes to reach it from \(u\) under channel selection. This \emph{{GM time label}}
is
\begin{equation}\label{eq:gm-time}
 \mathcal H(z)\coloneqq F\bigl(\zeta^{-1}(z)\bigr)
 =\MFTL\bigl(1-\zeta^{-1}(z)\bigr),\qquad 0<z\le z_0 .
\end{equation}
Figure~\ref{fig:ftl-time-label} {shows the same ideal FTL mean time in confidence}
and GM coordinates. In the right panel, the vertical difference
\(\mathcal H(z_\star)-\mathcal H(z)\) is the mean time ideal FTL takes
to reach a lower GM level \(z_\star\) from a one-leader posterior at
level \(z\). The converse uses the convexity of this curve to bound
the drift of \(\mathcal H(Z_t)\) under any policy.

\begin{lemma}[Convexity of the FTL mean time in the {target GM level}]
\label{lem:target-curvature}
The function \(\mathcal H\) of \eqref{eq:gm-time} is strictly decreasing and strictly convex on \((0,z_0]\), vanishes at \(z_0\), and has a \(C^2\) extension at \(z_0\).
\end{lemma}

In the converse, convexity lets us bound the contribution of GM fluctuations
to the drift of \(\mathcal H(Z_t)\). Appendix~\ref{app:time-curve} proves Lemma \ref{lem:target-curvature} by comparing the marginal time to raise the confidence with the corresponding change in the posterior's GM.

\subsection{Surfaces of constant posterior GM}\label{sec:surfaces}
\begin{figure}[H]
\centering
\includegraphics[width=0.44\linewidth]{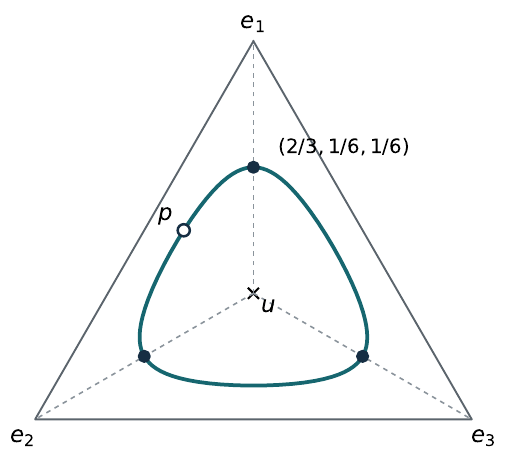}
\caption{The surface \(\mathcal P(2/3)\) in the three-channel simplex. Every point on the solid curve satisfies \(p_1p_2p_3=1/54\). The three filled points are on the one-leader rays, have the largest MAP confidence \(2/3\) and are farthest from \(u\). The open point has a smaller MAP confidence~\(1/2\).}
\label{fig:level}
\end{figure}

For each \(q\in[q_0,1)\), {all one-leader posteriors} \(p^{q,i}\) have GM \(\zeta(q)\). Write \(\mathcal P(q)\) for the {GM surface at this level} and \({Q_t^{\mathrm{ray}}}\) for {the confidence of the one-leader posterior at the same GM level as \(P_t\)}. Thus
\begin{equation}\label{eq:gm-level}
 \mathcal P(q)=\{p\in\Delta_{n-1}:z(p)=\zeta(q)\},\qquad
 {Q_t^{\mathrm{ray}}}=\zeta^{-1}(Z_t).
\end{equation}
Since \(\zeta\) is strictly decreasing, every interior posterior lies on exactly one such surface. {\(Q_t^{\mathrm{ray}}\) is the largest MAP confidence} anywhere on the GM surface through \({P_t}\). Thus \(Q_t\le {Q_t^{\mathrm{ray}}}\), with equality exactly on the one-leader rays. In Fig.~\ref{fig:level}, the entire curve \(\mathcal P(2/3)\) has GM level \((1/54)^{1/3}\). At a filled point the MAP confidence is \(2/3\), whereas at the open point it is only \(1/2\). {Specifying the terminal GM distribution is equivalent to specifying the law of} \({Q_\tau^{\mathrm{ray}}}=\zeta^{-1}(Z_\tau)\).

The next technical lemma has two uses. With \(f(x)=x^2\), it shows that the one-leader posteriors of Definition~\ref{def:one-leader} are farthest from \(u\) on each GM surface. This bounds GM fluctuations in Section~\ref{sec:uniform-converse}. With \(f(x)=x\log x\), it shows that the same posteriors minimize Shannon entropy on that surface.

\begin{lemma}[Maximum on a GM surface]\label{lem:geometry}
Fix \(q_0\le q<1\) and let \(s=(1-q)/(n-1)\).
If \(f\in C^2(0,1)\) and \(x^2f''(x)\) is strictly increasing,
then
\[
 \max_{p\in\mathcal P(q)}\sum_{i=1}^n f(p_i)
 =f(q)+(n-1)f(s).
\]
{The maximizers are the one-leader posteriors} \(p^{q,i}\), \(1\le i\le n\).
\end{lemma}

The same one-large-coordinate extremizer arises when one additive entropy is fixed and another is optimized~\cite[Th.~1]{BS}. In that result the summands are finite at zero. Here the constraint fixes \(\sum_i\log p_i\) on a surface of positive product. Appendix~\ref{app:level-geometry} proves the lemma directly on that surface.

\section{Optimal scanning from a uniform prior}\label{sec:uniform}
Section~\ref{sec:uniform-converse} proves the converse of Theorem~\ref{thm:uniform} using the GM time labels
\eqref{eq:gm-time}. Section~\ref{sec:uniform-attainment} proves the direct part by tracking the posterior of the channel selected for observation. Section~\ref{sec:losses} extends the results from error probability to a class of posterior losses.
It explains why {randomizing between two target confidences can improve} the mean time for log loss, whereas a single {target confidence} suffices for MAP error.
Section~\ref{sec:rayextension} {determines which terminal GM distributions are feasible} and the minimum mean time to realize each one.
We then use the same construction to extend Theorem~\ref{thm:uniform}
to {one-leader priors}.

\begingroup
\subsection{Converse: an outer bound for every policy}\label{sec:uniform-converse}

We bound the {mean time} of any policy in terms of the distribution
{of the terminal GM. Recall from}
\eqref{eq:gm-time} that \(\mathcal H(z)\) is {the GM time label, the ideal FTL mean time to reach GM level \(z\)
from the uniform prior under channel selection.} The bound applies to every posterior loss and requires no
eligibility assumption on the action set.

{Under channel selection, every channel gives the GM
the same drift, but the choice of channel changes how much the GM fluctuates.
At a fixed GM level, larger fluctuations make the convex time label increase
faster on average. Ideal FTL produces the largest fluctuations by observing
the leader at a one-leader posterior, and its time label has unit drift.
For a general action set, the drift is bounded by the action set's speed
\(\mathsf{s}\). Integrating this bound up to stopping gives the mean-time
lower bound below.}

\begin{lemma}[Mean-time lower bound]\label{lem:general-stopping}
Let \(\mathcal A\) be an action set of speed \({\mathsf{s}}\) as in
\eqref{eq:measurement-speed}. {For every full-support prior \(p\)} and every
policy \(\pi\) with \(\E_p^\pi\tau<\infty\),
\begin{equation}\label{eq:generalpotential}
  {\mathsf{s}}\,\E_p^\pi\tau
  \ge \E_p^\pi\mathcal H(Z_\tau)-\mathcal H(Z_0).
\end{equation}
\end{lemma}

To interpret \eqref{eq:generalpotential}, consider channel selection
from the uniform prior \(u\), so \({\mathsf{s}}=1\) and \(\mathcal H(Z_0)=0\).
If \(\pi\) stops on first reaching a {target GM level} \(z\), {its
mean hitting time is at least \(\mathcal H(z)\). This is immediate if that mean is infinite.} More generally, {the terminal GM under \(\pi\)
may vary} from one realization to another. Imagine drawing a target
before the first observation, independently of the signal and noise,
with the same distribution as \(Z_\tau\) under \(\pi\). Running ideal
FTL to this target takes mean time \(\E_u^\pi\mathcal H(Z_\tau)\).
By the lemma, even a policy that chooses its target adaptively needs
at least this much time on average to realize {the same terminal GM distribution}.

Before proving the lemma, we use it to establish the converse of
Theorem~\ref{thm:uniform}.
\phantomsection\label{pf:uniform-converse}
\begin{proof}[Proof of Theorem~\ref{thm:uniform}, converse]
Under the uniform prior \(u\), fix a policy \(\pi\in\Pi\) satisfying
{the average MAP error constraint \(1-\E_u^\pi Q_\tau\le h\)}. Then
\begin{equation}\label{eq:mean-map-bound}
\begin{aligned}
 {\mathsf{s}}\,\E_u^\pi\tau
 &\stackrel{\text{(a)}}{\ge} \E_u^\pi\mathcal H(Z_\tau)\\
 &\stackrel{\text{(b)}}{\ge} \E_u^\pi\MFTL(1-Q_\tau)\\
 &\stackrel{\text{(c)}}{\ge} \MFTL(1-\E_u^\pi Q_\tau)\\
 &\stackrel{\text{(d)}}{\ge} \MFTL(h).
\end{aligned}
\end{equation}
Step~\textup{(a)} follows from Lemma~\ref{lem:general-stopping}
since \(\mathcal H(Z_0)=0\).
For~\textup{(b)}, applying AM--GM to the \(n-1\) rivals gives
\(Z_\tau\le\zeta(Q_\tau)\) by~\eqref{eq:ray-gm}.
Since \(\mathcal H\) is decreasing by Lemma~\ref{lem:target-curvature},
\eqref{eq:gm-time} gives
\(\mathcal H(Z_\tau)\ge\mathcal H(\zeta(Q_\tau))=\MFTL(1-Q_\tau)\).
By~\eqref{eq:time-curvature}, \(\MFTL\) is convex and decreasing.
Hence~\textup{(c)} follows from Jensen's inequality,
and~\textup{(d)} follows from the error constraint.

Taking the infimum over all such policies gives
\[
 \frac{\MFTL(h)}{{\mathsf{s}}}\le M^\star(h)\le M_{\mathrm{a.s.}}^\star(h).\qedhere
\]
\end{proof}

\begin{proof}[Proof of Lemma~\ref{lem:general-stopping}]
By \eqref{eq:posterior-gm-dynamics}, observing any single channel gives
\(Z_t\) the same drift \(-\kappa Z_t\), where
\(\kappa\coloneqq(n-1)/(2n^2)\). The choice of channel affects the
instantaneous variance rate \(v_t\) of \(Z_t\). When the receiver observes
channel \(i\),
\[
 v_t=Z_t^2\left({P_{t,i}}-\frac1n\right)^2.
\]

For a general action \(a_t\), write \({\mathsf{s}}_t\) for its speed relative to
channel selection. By \eqref{eq:measurement-speed} and
\eqref{eq:posterior-gm-dynamics}, since \(u\cdot {\mathsf{P}}a_t=0\),
\[
 {\mathsf{s}}_t\coloneqq\frac{n}{n-1}\|{\mathsf{P}}a_t\|_2^2\le{\mathsf{s}},\qquad
 v_t=Z_t^2\bigl(({P_t}-u)\cdot {\mathsf{P}}a_t\bigr)^2.
\]
Thus \(Z_t\) has drift \(-\kappa{\mathsf{s}}_t Z_t\) and
\(\dd[Z]_t=v_t\dd t\).

As shown in Appendix~\ref{app:observation-details}, {a full-support prior
keeps the posterior} in the interior at every finite time.
Lemma~\ref{lem:target-curvature} gives a \(C^2\) extension of
\(\mathcal H\) at \(1/n\). Applying It\^o's formula, {including at
the uniform posterior, gives}
\begin{equation}\label{eq:potential-dynamics}
\begin{aligned}
 \dd\mathcal H(Z_t)&=r_t\dd t+\sigma_t\dd\widebar{W}_t,\\
 r_t&=-\kappa{\mathsf{s}}_t Z_t\mathcal H'(Z_t)
       +\tfrac12\mathcal H''(Z_t)v_t,\\
 \sigma_t&=-Z_t\mathcal H'(Z_t)\bigl(({P_t}-u)\cdot {\mathsf{P}}a_t\bigr).
\end{aligned}
\end{equation}

Fix a GM level \(z=\zeta(q)\). At the one-leader posterior \(p^{q,i}\),
observing channel \(i\) gives the GM variance rate
\[
 v_{\FTL}(z)\coloneqq z^2\left(q-\frac1n\right)^2.
\]
To see why this is maximal under channel selection, suppose \(Z_t=z\),
so \({P_t}\in\mathcal P(q)\) by \eqref{eq:gm-level}.
By Lemma~\ref{lem:geometry} with \(f(x)=x^2\), \(p^{q,i}\) maximizes
\(\|p-u\|_2^2=\sum_j p_j^2-1/n\) on this surface. Cauchy--Schwarz
therefore gives
\begin{equation}\label{eq:geometry}
\begin{aligned}
 v_t&=z^2\bigl(({P_t}-u)\cdot {\mathsf{P}}a_t\bigr)^2\\
 &\le z^2\|{P_t}-u\|_2^2\|{\mathsf{P}}a_t\|_2^2\\
 &\le z^2\frac{n}{n-1}\left(q-\frac1n\right)^2\|{\mathsf{P}}a_t\|_2^2
 ={\mathsf{s}}_t v_{\FTL}(z).
\end{aligned}
\end{equation}
For channel selection, \({\mathsf{s}}_t=1\). Both inequalities are equalities
when \({P_t}=p^{q,i}\) and \(a_t=e_i\), since \(p^{q,i}-u\) is proportional
to \({\mathsf{P}}e_i\). Thus ideal FTL attains the largest GM variance rate over
all posteriors on \(\mathcal P(q)\) and all channel choices.

We can compute the drift of the {GM time label} on a ray in two ways.
For \(q>q_0\), observing the leader preserves equal rivals until
confidence returns to \(q_0\). In GM coordinates, the drift is given
by \eqref{eq:potential-dynamics}. In confidence coordinates,
\(\mathcal H(\zeta(q))=F(q)\) by \eqref{eq:gm-time}, and the
variance rate of confidence is \(q^2(1-q)^2\). Thus It\^o's formula
and \eqref{eq:time-curvature} give
\begin{equation}\label{eq:unit-ray-drift}
 -\kappa z\mathcal H'(z)+\tfrac12\mathcal H''(z)v_{\FTL}(z)
 =\tfrac12 q^2(1-q)^2F''(q)=1.
\end{equation}
The identity extends to \(q=q_0\) by continuity.

For channel selection, subtracting \eqref{eq:unit-ray-drift} at \(z=Z_t\) from
the drift in \eqref{eq:potential-dynamics} gives
\begin{equation}\label{eq:potential-drift-bound}
 r_t-1=\tfrac12\mathcal H''(Z_t)
 \bigl(v_t-v_{\FTL}(Z_t)\bigr)\le 0.
\end{equation}
The inequality follows from \eqref{eq:geometry} and the convexity of
\(\mathcal H\) in Lemma~\ref{lem:target-curvature}. Thus the difference
in GM variance rates accounts for the entire difference in the drifts
of the {GM time label}. For a general action, multiplying the FTL drift
identity by \({\mathsf{s}}_t\) before subtracting gives
\begin{equation}\label{eq:rate-bound}
 0\le r_t={\mathsf{s}}_t+\tfrac12\mathcal H''(Z_t)
 \bigl(v_t-{\mathsf{s}}_t v_{\FTL}(Z_t)\bigr)\le{\mathsf{s}}_t\le{\mathsf{s}}.
\end{equation}

We can now integrate \eqref{eq:potential-dynamics} up to \(\tau\).
By Lemma~\ref{lem:target-curvature}, \(\mathcal H\) is decreasing and
convex, so both terms on the left of \eqref{eq:unit-ray-drift} are
nonnegative. Their sum is one, hence \(Z_t|\mathcal H'(Z_t)|\le1/\kappa\).
The actions and posteriors are bounded, so \(|\sigma_t|\le C_n\) for
a finite constant \(C_n\).
Since \(\E_p^\pi\int_0^\tau\sigma_t^2\dd t\le C_n^2\E_p^\pi\tau<\infty\),
the stopped Brownian integral is square-integrable and has mean
zero~\cite[Sec.~3.2]{KS}. Taking expectations and using
\eqref{eq:rate-bound} gives
\[
 \E_p^\pi\mathcal H(Z_\tau)-\mathcal H(Z_0)
 =\E_p^\pi\int_0^\tau r_t\dd t
 \le{\mathsf{s}}\,\E_p^\pi\tau .\qedhere
\]
\end{proof}

\begin{remark}[The Dolinar's receiver]\label{rem:dolinar}
A related example of experimental design, encountered in optical
communications, consists of deciding between two coherent waveforms.
For any fixed observation duration, Dolinar's receiver~\cite{Dolinar}
achieves the lowest error probability among all feasible measurements.
The same feedback rule achieves this minimum for every such duration.
Katz et al.~\cite[Sec.~IV]{KSK} show this optimality by bounding the
evolution of the Bhattacharyya parameter \(\sqrt{{P_{t,1}}{P_{t,2}}}\),
which is the posterior GM in the binary case, and then using a convexity
argument. Interestingly, while in Gaussian channel selection we use a
rule that locally maximizes the GM variance rate \(v_t\) in
\eqref{eq:geometry}, Dolinar's receiver has deterministic GM evolution.
\end{remark}
\par
\endgroup

\subsection{Direct: the \texorpdfstring{\(\delta\)}{delta}-FTL policy}\label{sec:uniform-attainment}
In this subsection, we prove the direct part of
Theorem~\ref{thm:uniform} by analyzing an approximation to FTL.
As shown in the converse proof, at a one-leader posterior
\(p^{q,i}\), the leader's action \(a_\star^{(i)}\) maximizes
the instantaneous drift of \(\mathcal H(Z_t)\) over all feasible
actions, achieving \({\mathsf{s}}\) in~\eqref{eq:rate-bound}.
The difficulty arises when all channels tie, since the selected
channel's posterior probability can immediately fall below
\(1/n\), potentially leading to infinitely many switches
in finite time. To avoid this, in \(\delta\)-FTL the receiver
continues to observe the selected channel even if it loses the
lead. Unless the receiver stops first, it selects a new leader
when the selected channel's posterior probability falls to
\(1/n-\delta\).

\begin{definition}[\(\delta\)-FTL observation rule]\label{def:elections}
Start from the uniform prior with an eligible action set and fix
\(0<\delta<1/n\). Let \(S_0=0\). At each switching time \(S_k\), the receiver selects a leader \(I_k\), breaking ties by the lowest channel index. It uses the corresponding action \(a_\star^{(I_k)}\) of Section~\ref{sec:eligible} until the next switching time
\begin{equation}\label{eq:switching-time}
 S_{k+1}\coloneqq\inf\{t>S_k:{P_{t,I_k}}\le q_0-\delta\}.
\end{equation}
\end{definition}

For Theorem~\ref{thm:uniform}, the policy \(\pi_\delta\) follows
this rule until the first time \(\tau_b^{\pi_\delta}\) that
\(Q_t\) reaches \(b=1-h\). The receiver then declares a leader.
Stopping takes precedence over switching.%
\footnote{The cyclic scan
in~\cite[Sec.~2, pp.~167--169]{Dragalin} also uses two thresholds.
It applies a likelihood-ratio test on each visit and completes the
first cycle containing an upper crossing. Here both switching and
stopping use the posterior given all the receiver's information up to that time.}

We compare the mean time of this policy with the lower bound
{in~\eqref{eq:mean-map-bound}. Using \(F\) from~\eqref{eq:time-curvature},
we define the mean hitting time \(T_\delta(b)\) and the speed-scaled FTL
mean time \(t(b)\) by}
\begin{equation}\label{eq:confidence-time}
 T_\delta(b)\coloneqq\E_u^{\pi_\delta}\tau_b^{\pi_\delta},\qquad
 t(b)\coloneqq\frac{F(b)}{{\mathsf{s}}}=\frac{\MFTL(1-b)}{{\mathsf{s}}},
 \qquad q_0\le b<1.
\end{equation}
The key observation is that each switch can decrease \(F\),
evaluated at the selected channel's posterior probability,
by at most \(O(\delta^2)\), while the expected number of
switches is \(O(1/\delta)\). Thus the total expected penalty
due to switching is \(O(\delta)\).
\phantomsection\label{pf:uniform-achievability}

\begin{proof}[Proof of the direct part of Theorem~\ref{thm:uniform}]
If \(b=q_0\), declare any channel immediately. Otherwise, write
\(\tau=\tau_b^{\pi_\delta}\) and \(\ell=q_0-\delta\).
Continuity of the posterior makes the election times stopping times.
Each chosen action takes effect just after the election and remains
in force through the end of the term, giving a predictable action process.

Let \(R_t={P_{t,I_k}}\) for \(S_k\le t<S_{k+1}\) and \(t<\tau\), and
put \(R_\tau=R_{\tau-}\). Between switches, \eqref{eq:filter} gives
\(\dd R_t=\mathsf{g}\,R_t(1-R_t)\dd\widebar{W}_t\), where \(\mathsf{g}\) is the drift
gap of the elected action and \(\mathsf{g}^2={\mathsf{s}}\).
At each switch the posterior vector is continuous, but \(R_t\) jumps
from \(\ell\) to the new leader's probability \(R_{S_k}\ge q_0\).
A rival may reach \(b\) first, so we use only \(\ell\le R_t\le b\)
up to and including \(\tau\).

\emph{Number of switches.}
Fix \(s>0\) and an integer \(K\ge1\). Set \(T=\tau\wedge s\wedge S_K\)
and put \(N_T=\#\{k\ge1:S_k\le T,\ S_k<\tau\}\). Each switch adds at least \(\delta\) to \(R_t\), which has zero
drift between switches. Summing over the terms gives
\begin{equation}\label{eq:delta-switch-bound}
 \delta\,\E_u^{\pi_\delta} N_T
 \le \E_u^{\pi_\delta}\sum_{k=1}^{N_T}(R_{S_k}-\ell)
 =\E_u^{\pi_\delta} R_T-q_0\le b-q_0.
\end{equation}
This bound is independent of \(s\) and \(K\), so the expected number
of switches before stopping is finite. In particular the switches
cannot accumulate in finite time and \(T\uparrow\tau\) almost surely
as \(s,K\to\infty\). With no stopping target, taking \(T=s\wedge S_K\) and \(R_T\le1\)
again rules out accumulation of switches.

\emph{{Mean time}.}
By \eqref{eq:time-curvature} and It\^o's formula, between switches
\begin{equation}\label{eq:delta-ito}
 \dd F(R_t)=F'(R_t)\dd R_t+
   \tfrac{{\mathsf{s}}}{2}R_t^2(1-R_t)^2F''(R_t)\dd t
 =F'(R_t)\dd R_t+{\mathsf{s}}\dd t.
\end{equation}
Since \(F(q_0)=0\), summing \eqref{eq:delta-ito} over the terms and
accounting for the jumps gives
\begin{equation}\label{eq:delta-time-bound}
\begin{aligned}
 {\mathsf{s}}\,\E_u^{\pi_\delta} T
 &=\E_u^{\pi_\delta} F(R_T)+\E_u^{\pi_\delta}\sum_{k=1}^{N_T}
     \bigl[F(\ell)-F(R_{S_k})\bigr]\\
 &\le \E_u^{\pi_\delta} F(R_T)+F(\ell)\E_u^{\pi_\delta} N_T\\
 &\le F(b)+F(\ell)\left(1+\frac{b-q_0}{\delta}\right).
\end{aligned}
\end{equation}
The stochastic integrals here and in \eqref{eq:delta-switch-bound}
have mean zero since \(T\le s\) and the integrands are bounded on
\([\ell,b]\). The first inequality uses \(F\ge0\). The second uses
\eqref{eq:delta-switch-bound} and convexity, which gives
\(F(R_T)\le\max\{F(\ell),F(b)\}\).

Both \(F\) and \(F'\) vanish at \(q_0\), so \(F(\ell)=O(\delta^2)\).
Letting \(s,K\to\infty\) in \eqref{eq:delta-time-bound} and applying
monotone convergence to \(T\) yields
\begin{equation}\label{eq:election-bracket}
 {\mathsf{s}} T_\delta(b)\le \MFTL(1-b)+O(\delta),
 \qquad q_0\le b<1,
\end{equation}
uniformly in \(b\).%
\footnote{Keeping the signed sum in \eqref{eq:delta-time-bound}
improves the uniform remainder to \(O_n(\delta^2)\).
At elections all coordinates are \(q_0+O_n(\delta)\)
(Appendix~\ref{app:leader-construction}). There
\(F(r)=-\kappa^{-1}\log(n\zeta(r))+O_n(\delta^3)\) by Taylor expansion,
using \eqref{eq:ray-gm} also below \(q_0\) and \(\kappa=(n-1)/(2n^2)\).
The rival probabilities remain proportional during each term, so
\(Z_t/\zeta(R_t)\) is constant until the next switch. The logarithmic
terms telescope to \(\kappa^{-1}\log[\zeta(R_{S_{N_T}})/Z_{S_{N_T}}]
=O_n(\delta^2)\). The expected Taylor remainder is
\(O_n(\delta^3\E_u^{\pi_\delta} N_T)=O_n(\delta^2)\) by \eqref{eq:delta-switch-bound}.}

By continuity, the declared channel has posterior probability \(b\)
at stopping, so {the posterior MAP error is \(h\) almost surely}. Thus
\(M_{\mathrm{a.s.}}^\star(h)\le T_\delta(b)\) for every \(0<\delta<q_0\).
Letting \(\delta\downarrow0\) in \eqref{eq:election-bracket} gives
\[
 M_{\mathrm{a.s.}}^\star(h)\le t(b)=\frac{\MFTL(h)}{{\mathsf{s}}}.\qedhere
\]
\end{proof}

Bayraktar and Kravitz~\cite[Secs.~4--6]{BK} consider an unlimited supply
of independent Brownian channels. There a switch starts a fresh channel
at its prior probability \(a\). For \(a=q_0\), the mean-time curve,
{optimal target confidence, and} {time-penalized Bayes risk} coincide with those in
Theorem~\ref{thm:uniform} and Corollary~\ref{cor:id-budget-price}
for channel selection. Appendix~\ref{app:independent} gives a direct
proof that also allows the receiver to revisit channels.
For fixed \(b>q_0\), the excess mean time of the fresh-channel rule
is of order \(\delta\) by~\eqref{eq:independent-margin}, while
\(\delta\)-FTL retains the information about the rivals at each switch
and has excess mean time \(O_n(\delta^2)\).

\subsection{General posterior losses}\label{sec:losses}
\phantomsection\label{sec:loss-results}

We saw that for channel identification, a single {target confidence} is optimal even if the constraint on the probability of error holds only on average. For log loss, on the other hand, we saw in Section~\ref{sec:shannon-results} that {it can pay to randomize the target confidence}. What property of the loss accounts for this difference?

The converse in Section~\ref{sec:uniform-converse} bounds the mean
duration {in terms of the terminal GM}. To apply this bound to a
posterior loss \(G\), we first ask how small \(G\) can be at each GM
level. Recall from \eqref{eq:gm-level} that \(\mathcal P(b)\) consists
of all posteriors with the same GM as the one-leader posterior
\(p^{b,i}\) of Definition~\ref{def:one-leader}.

\begin{definition}[Ray-minimal loss]\label{def:level-loss}
A posterior loss \(G\) is \emph{ray-minimal} if, at each fixed GM, it
is minimized when all rivals of the leader are equally likely.
That is, for every \(b\in[q_0,1)\) and every channel \(i\),
\begin{equation}\label{eq:level-loss}
 \ell_G(b)\coloneqq G(p^{b,i})=\min_{p\in\mathcal P(b)}G(p).
\end{equation}
\end{definition}

\phantomsection\label{pf:entropy-membership}
By Lemma~\ref{lem:geometry}, \(G\) is ray-minimal whenever
\(-G(p)=\sum_i f(p_i)\) for a function \(f\) satisfying
the hypotheses of the lemma. All the losses in
\hyperref[sec:loss-examples]{Section~\ref*{sec:level-law}} are ray-minimal,
as shown in \hyperref[pf:entropy-geometry]{Appendix~\ref*{app:terminal-losses}}.

For both MAP error and Shannon entropy, \(\ell_G(b)\) decreases strictly
with confidence \(b\). Whether randomization saves time depends on the
shape of the loss--time curve
\begin{equation}\label{eq:ray-time-loss}
 \bigl(\ell_G(b),t(b)\bigr),\qquad q_0\le b<1,
\end{equation}
{where \(t(b)\) is the speed-scaled FTL mean time in}~\eqref{eq:confidence-time}.
{Randomizing between two target confidences traces} the chord joining the
corresponding points. Where the chord lies below the curve, the receiver
can achieve the same average loss in less time.

In the following theorem, {\(B\) denotes the randomized target confidence, drawn before the first observation, with values in
\([q_0,1)\)}, and \(\lvert\operatorname{supp}(B)\rvert\) denotes the
number of values in its support. We consider loss bounds
\(\inf_{q_0\le b<1}\ell_G(b)<h\le\ell_G(q_0)\).
On this interval, \(\operatorname{conv} F\) denotes the lower convex
envelope of \(F\), the largest convex function that does not exceed \(F\).

\begin{theorem}[Optimal mean time for ray-minimal losses]\label{thm:randomized-ftl}
Consider the uniform prior and an eligible action set of speed \({\mathsf{s}}\).
Let \(G\) be a bounded, continuous, ray-minimal loss on the open simplex.
For every such loss bound \(h\),
\begin{subequations}\label{eq:randomized-ftl}
\begin{equation}\label{eq:loss-envelope}
 M_G^\star(h)
 =\bigl(\operatorname{conv} M_{G,\mathrm{a.s.}}^\star\bigr)(h)
 =\inf_{\substack{\E\ell_G(B)\le h\\
                  \lvert\operatorname{supp}(B)\rvert\le2}}\E t(B).
\end{equation}
If, in addition, \(\ell_G\) is strictly decreasing, then
\begin{equation}\label{eq:loss-single-threshold}
 M_{G,\mathrm{a.s.}}^\star(h)=t\bigl(\ell_G^{-1}(h)\bigr)
 =\frac{\MFTL\bigl(1-\ell_G^{-1}(h)\bigr)}{{\mathsf{s}}}.
\end{equation}
\end{subequations}
Consequently, \(M_G^\star(h)=M_{G,\mathrm{a.s.}}^\star(h)\) for every \(h\) in the stated interval if and only if \(M_{G,\mathrm{a.s.}}^\star\) is convex there.
\end{theorem}

Thus, under an average loss constraint, adapting the target to the
{observations offers no advantage over randomizing between two target
confidences before observing}. To approach the minimum mean time, the
receiver draws \(B\) independently of the signal and noise and runs
\(\delta\)-FTL as in Section~\ref{sec:uniform-attainment} until \(Q_t=B\),
stopping immediately if \(B=q_0\).
For the {per-realization loss constraint}, when \(\ell_G\) is strictly decreasing,
{a single fixed target confidence suffices} to approach the infimum
in \eqref{eq:loss-single-threshold}.

The same curve also answers the reverse question in
\eqref{eq:budget-value} {and gives the time-penalized Bayes risk in \eqref{eq:value}}.
As shown in \hyperref[pf:loss-guarantees]{Appendix~\ref*{app:terminal-losses}},
for a mean-time budget \(m\ge0\) and {a cost \(c>0\) per unit time, respectively},
\begin{equation}\label{eq:loss-budget-price}
 L_G^\star(m)=\inf_{B:\,\E t(B)\le m}\E\ell_G(B),\qquad
 J_c^\star(u)=\min_{q_0\le b<1}\{\ell_G(b)+c\,t(b)\}.
\end{equation}
{Thus a single target confidence suffices to minimize the time-penalized Bayes risk.}

\begin{proof}[Proof of Theorem~\ref{thm:randomized-ftl}]
\phantomsection\label{pf:fixed-law-comparison}
{For any policy \(\pi\), write \(Q_\tau^{\mathrm{ray}}=\zeta^{-1}(Z_\tau)\).} Since \(\mathcal H(Z_0)=0\),
\(\mathcal H(Z_\tau)={\mathsf{s}} t({Q_\tau^{\mathrm{ray}}})\), and \({P_\tau}\in\mathcal P({Q_\tau^{\mathrm{ray}}})\),
the time bound \eqref{eq:generalpotential} and ray-minimality
\eqref{eq:level-loss} give
\begin{equation}\label{eq:joint-ray-bounds}
 \E_u^\pi\tau\ge\E_u^\pi t({Q_\tau^{\mathrm{ray}}}),\qquad
 G({P_\tau})\ge\ell_G({Q_\tau^{\mathrm{ray}}})\quad\text{almost surely}.
\end{equation}

Now stop \(\delta\)-FTL at a fixed confidence \(b>q_0\).
Since \({Q_\tau^{\mathrm{ray}}}\ge Q_\tau=b\), the time bound above and
\eqref{eq:election-bracket} give
\(t(b)\le T_\delta(b)\le t(b)+O_n(\delta)/{\mathsf{s}}\), uniformly in \(b\).
By Lemma~\ref{lem:ray-closeness} in Appendix~\ref{app:leader-construction},
\({P_\tau}=p^{{Q_\tau^{\mathrm{ray}}},i}+o_n(1)\) uniformly over realizations, where \(i\)
is the elected channel. Taking the largest coordinate gives
\(b={Q_\tau^{\mathrm{ray}}}+o_n(1)\). Thus \({P_\tau}=p^{b,i}+o_n(1)\), so by continuity
\(G({P_\tau})\to\ell_G(b)\) uniformly over realizations as \(\delta\downarrow0\).
For \(b=q_0\), immediate stopping gives \(t(q_0)=0\) and loss \(\ell_G(q_0)\).

\emph{Per-realization loss constraint.}
Under this constraint, \eqref{eq:joint-ray-bounds} gives
\(\ell_G({Q_\tau^{\mathrm{ray}}})\le h\) almost surely.
Hence \({Q_\tau^{\mathrm{ray}}}\ge b_h\coloneqq\min\{b:\ell_G(b)\le h\}\).
Conversely, whenever \(\ell_G(b)<h\), uniform convergence ensures that
\(\delta\)-FTL at confidence \(b\) meets the constraint for all sufficiently
small \(\delta\). Since \(t\) is increasing,
\[
 t(b_h)\le M_{G,\mathrm{a.s.}}^\star(h)\le\inf_{b:\,\ell_G(b)<h}t(b).
\]
By continuity of \(t\), the bounds coincide {whenever target confidences with}
\(\ell_G(b)<h\) approach \(b_h\) from above. In particular, if \(\ell_G\)
is strictly decreasing, \(b_h=\ell_G^{-1}(h)\), giving
\eqref{eq:loss-single-threshold}.

\phantomsection\label{pf:vc-convexity}
\emph{Average loss constraint.}
Write \(C=\operatorname{conv}M_{G,\mathrm{a.s.}}^\star\) and \(h_0=\ell_G(q_0)\).
At \(h_0\), immediate stopping gives zero in \eqref{eq:loss-envelope}.
The bounds on \(M_{G,\mathrm{a.s.}}^\star\) above make \(C\) finite, and since \(C\ge0=C(h_0)\),
extending \(C\) by zero above \(h_0\) gives a convex, nonincreasing function.

\phantomsection\label{pf:vc-jensen}
For every \(\varepsilon>0\), the upper bound on \(M_{G,\mathrm{a.s.}}^\star\) gives
\(C(\ell_G(b)+\varepsilon)\le t(b)\).
If \(\E_u^\pi G({P_\tau})\le h\), then \(\E_u^\pi\ell_G({Q_\tau^{\mathrm{ray}}})\le h\)
by \eqref{eq:joint-ray-bounds}. Hence Jensen's inequality gives
\[
 C(h+\varepsilon)\le \E_u^\pi C(\ell_G({Q_\tau^{\mathrm{ray}}})+\varepsilon)
 \le \E_u^\pi t({Q_\tau^{\mathrm{ray}}})\le \E_u^\pi\tau.
\]
Letting \(\varepsilon\downarrow0\) gives \(C(h)\le M_G^\star(h)\)
by continuity. The same argument with \(B\) in place of \({Q_\tau^{\mathrm{ray}}}\)
gives \(C(h)\le\E t(B)\) whenever \(\E\ell_G(B)\le h\).

\phantomsection\label{pf:random-threshold}
To approach both bounds, first tighten the loss constraint slightly
to \(\inf_b\ell_G(b)<h'<h\). Then \(C(h')\) is the infimum of
\(\sum_j\lambda_j M_{G,\mathrm{a.s.}}^\star(h_j)\) over finite mixtures
with \(\sum_j\lambda_j h_j=h'\). Indeed, this infimum is convex by
mixing, lies below \(M_{G,\mathrm{a.s.}}^\star\), and is at least \(C\)
by Jensen's inequality. Two points suffice. If three weights are positive,
we can vary them while keeping their sum and \(h'\) fixed. Choose the
direction that does not increase the mean time and continue until one
weight vanishes. Repeat until at most two remain.

Choose such a mixture within \(\eta>0\) of \(C(h')\) and draw
\(B=b_{h_j}\) with probability \(\lambda_j\). By the definition of
\(b_{h_j}\) and the lower bound on \(M_{G,\mathrm{a.s.}}^\star\),
\[
 \E\ell_G(B)\le h'<h,\qquad
 \E t(B)\le\sum_j\lambda_j M_{G,\mathrm{a.s.}}^\star(h_j)\le C(h')+\eta.
\]
Running \(\delta\)-FTL to confidence \(B\) gives mean loss tending to
\(\E\ell_G(B)\) and mean time tending to \(\E t(B)\). Since \(h'<h\),
the average loss constraint holds for all sufficiently small \(\delta\).
Letting \(h'\uparrow h\) and \(\eta\downarrow0\) proves
\eqref{eq:loss-envelope}, from which the convexity criterion follows.
\end{proof}

\medskip
\noindent\textbf{Applications.}
We now examine the implications of the theorem for specific loss functions.
For MAP error, \(\ell_G(b)=1-b\), so \eqref{eq:loss-single-threshold}
gives \(M_{\mathrm{a.s.}}^\star(h)=\MFTL(h)/{\mathsf{s}}\).
This is convex in \(h\) by \eqref{eq:time-curvature}, so
\eqref{eq:loss-envelope} recovers Theorem~\ref{thm:uniform}.

With an erasure option at cost \(\rho\), the loss on the ray is
\(\ell_{G_\rho}(b)=\min\{\rho,1-b\}\). Its flat part up to \(b=1-\rho\)
leads to a different conclusion.
For \(0<h<\rho\), the {per-realization loss constraint} rules out erasure, so
Theorem~\ref{thm:uniform} gives \(M_{G_\rho,\mathrm{a.s.}}^\star(h)=t(1-h)\).
At \(h=\rho\) the receiver can erase immediately.
Under the {average loss constraint}, it can randomize between these two decisions.
For \(0<e<h<\rho\), run \(\delta\)-FTL to confidence \(1-e\) with probability
\(r=(\rho-h)/(\rho-e)\) and erase immediately otherwise.
The mean loss is \(re+(1-r)\rho=h\), so letting \(\delta\downarrow0\)
gives \(M_{G_\rho}^\star(h)\le r\,t(1-e)\).
Holding \(e\) fixed and letting \(h\uparrow\rho\), the minimum mean
time tends to zero under the {average loss constraint} and to
\(t(1-\rho)>0\) under the {per-realization loss constraint}.

For log loss, the loss on the ray decreases strictly, yet randomization
can still help. To see where it helps, we return to the mean-time
budget of Section~\ref{sec:shannon-results} and view the same curve
in terms of information gain.

\phantomsection\label{sec:entropy-thresholds}
\begin{proof}[Proof of Theorem~\ref{thm:mi}]
Since \(\ell_G(b)=\mathsf H_n(1-b)\) by~\eqref{eq:entropy-error}, the information gain at
confidence \(b\) with equally likely rivals is
\begin{equation}\label{eq:shannon-gain}
 I_n(b)\coloneqq\log n-\mathsf H_n(1-b)
 =b\log\frac{b}{q_0}+(1-b)\log\frac{1-b}{1-q_0}.
\end{equation}
The mean-time budget formula in \eqref{eq:loss-budget-price} gives
the lower convex envelope of \(m\mapsto\ell_G(t^{-1}(m))\), as shown
in \hyperref[pf:loss-guarantees]{Appendix~\ref*{app:terminal-losses}}.
Since \(t^{-1}(m)=1-h_m\) by \eqref{eq:shannon-parameters},
\(\log n-L_{{\mathsf H}}^\star(m)\) is the smallest concave function above
\(f(m)\coloneqq I_n(1-h_m)\).
Appendix~\ref{app:information-frontier} shows that \(f\) is concave
for \(n=2\). For \(n>2\), it suffices to replace \(f\) on
\([0,m_\dagger]\) by the chord joining its endpoints.
Since \(f(0)=0\) and \(f(m_\dagger)=I_n(1-1/n)=\frac{n-2}{n}\log(n-1)\),
this gives \eqref{eq:shannon-loss}.
\end{proof}

We can now compare the two loss constraints at the same
{loss bound}, as stated in~\eqref{eq:shannon-loss-comparison}.

Write \(h=\mathsf H_n(1-b)\) with \(q_0<b<1\).
By \eqref{eq:loss-single-threshold}, \(M_{{\mathsf H},\mathrm{a.s.}}^\star(h)=t(b)\).
Fano's inequality~\cite[Th.~2.10.1]{CT} gives
\(\mathsf H({P_\tau})\le\mathsf H_n(1-b)\) at confidence \(b\),
with equality when the rivals are equally likely.
{Thus this target confidence meets} the {per-realization loss constraint} for every \(\delta\).
Put \(b_\dagger\coloneqq1-1/n\) and
\(I_\dagger\coloneqq I_n(b_\dagger)\).
For \(n>2\), the range \(\mathsf H_n(1/n)<h<\log n\) corresponds to
\(q_0<b<b_\dagger\), where the chord lies strictly above \(f\).
Thus the mean time required for average gain \(I_n(b)\) satisfies
\[
 M_{{\mathsf H}}^\star(h)=m_\dagger\frac{I_n(b)}{I_\dagger}<t(b)=M_{{\mathsf H},\mathrm{a.s.}}^\star(h).
\]
Indeed, \eqref{eq:shannon-loss} gives the lower bound.
Running \(\delta\)-FTL to \(b_\dagger\) with probability \(I_n(b)/I_\dagger\)
and stopping immediately otherwise guarantees this gain and approaches
the bound by \eqref{eq:election-bracket}.
For \(b\ge b_\dagger\) or \(n=2\), \eqref{eq:shannon-loss} gives
\(M_{{\mathsf H}}^\star(h)=t(b)\).

\subsection{Prescribing the terminal GM distribution}\label{sec:rayextension}

In Section~\ref{sec:losses}, we chose {a distribution of target
confidences} to meet a loss constraint. {Suppose now that the terminal GM distribution is prescribed.} Can the receiver realize
this distribution exactly, and how much time does it need?

{Recall from \eqref{eq:gm-level} that
\(Q_t^{\mathrm{ray}}=\zeta^{-1}(Z_t)\) is the confidence of the one-leader posterior
with the same GM as \(P_t\). Since \(Z_t=\zeta(Q_t^{\mathrm{ray}})\), {specifying the
law of \(Q_\tau^{\mathrm{ray}}\) is equivalent to specifying the terminal GM distribution.}
The actual confidence \(Q_t\) gives the leader's probability, and the
GM also depends on how the remaining probability is distributed among
the rivals. This distinction matters for \(\delta\)-FTL. When
\(Q_t=b\), the rivals may have unequal probabilities, in which case
\(Z_t<\zeta(b)\) and \(Q_t^{\mathrm{ray}}>b\). To realize the prescribed GM level
\(\zeta(b)\) exactly, we stop the first time \(Z_t=\zeta(b)\).}
{From \(u\), this occurs no later than the first time \(Q_t=b\).} Indeed, by continuity and \(Q_t\le {Q_t^{\mathrm{ray}}}\),
\begin{equation}\label{eq:gm-first-entry}
 \sigma_b\coloneqq\inf\{t\ge0:{Q_t^{\mathrm{ray}}}=b\}
 \le\inf\{t\ge0:Q_t=b\}=\tau_b^{\pi_\delta}.
\end{equation}

{Thus every prescribed GM level in \((0,z_0]\) can be reached from the uniform prior.}
More generally, suppose the receiver starts partway
along a one-leader ray, at \(p^{q,i}\) of Definition~\ref{def:one-leader}.
The initial leader's posterior is a bounded martingale with mean \(q\).
Since \({P_{\tau,i}}\le Q_\tau\le {Q_\tau^{\mathrm{ray}}}\), {any prescribed law of \(Q_\tau^{\mathrm{ray}}\) must have mean at least \(q\).
This is the only restriction on its law.}

\begin{theorem}[Prescribed {terminal GM distribution}]\label{thm:terminal-law}
Let the action set be eligible with speed \({\mathsf{s}}\), let \(p=p^{q,i}\),
and let \(\mu\) be a probability law on \([q_0,1)\).
There exists an almost surely finite stopping time at which
\({Q_\tau^{\mathrm{ray}}}\) has law \(\mu\) if and only if
\(\bar q\coloneqq\int b\,\mu(\dd b)\ge q\).
For every such law, with \(t\) as in \eqref{eq:confidence-time},
\begin{equation}\label{eq:level-law-value}
 \inf_{\pi:\,\operatorname{Law}_p^\pi({Q_\tau^{\mathrm{ray}}})=\mu}
 \E_p^\pi\tau
 =\int_{[q_0,1)} t(b)\,\mu(\dd b)-t(q).
\end{equation}
A finite {mean time} is possible precisely when the integral is
finite. In that case, there is a sequence of policies, each realizing
\(\mu\) exactly, whose {mean times} approach \eqref{eq:level-law-value}
and whose mean losses approach \(\int\ell_G(b)\,\mu(\dd b)\) for every
bounded continuous ray-minimal loss \(G\).

If \(\bar q=q\), every policy realizing \(\mu\) satisfies
\({P_\tau}=p^{{Q_\tau^{\mathrm{ray}}},i}\) almost surely. In this case, whenever the
integral is finite, the receiver can attain the infimum in
\eqref{eq:level-law-value} using only the action \(a_\star^{(i)}\).
\end{theorem}

For the uniform prior \(q=q_0\), the condition on \(\bar q\) is
automatic and \(t(q_0)=0\). Thus the least mean time is simply the
average of the optimal times for the individual targets. In particular,
the receiver gains no time by choosing more demanding targets when
evidence accumulates quickly. For \(q>q_0\),
whenever the law is feasible in finite mean time, we save exactly
the mean time \(t(q)\) needed to reach {GM level \(\zeta(q)\)
from the uniform prior}.

\phantomsection\label{pf:terminal-law}
\begin{proof}[Proof of Theorem~\ref{thm:terminal-law}]
For any policy realizing \(\mu\), optional stopping for the bounded
martingale \({P_{t,i}}\) gives
\[
 q=\E_p^\pi {P_{\tau,i}}\le\E_p^\pi Q_\tau\le\E_p^\pi {Q_\tau^{\mathrm{ray}}}=\bar q.
\]
If \(\bar q=q\), the pointwise inequalities \({P_{\tau,i}}\le Q_\tau\le {Q_\tau^{\mathrm{ray}}}\)
must therefore be equalities almost surely. By Section~\ref{sec:surfaces},
the posterior at stopping then lies on the initial ray, \({P_\tau}=p^{{Q_\tau^{\mathrm{ray}}},i}\).

For any finite-mean policy realizing \(\mu\), the time bound
\eqref{eq:generalpotential} and the identity
\(\mathcal H(Z_t)={\mathsf{s}} t({Q_t^{\mathrm{ray}}})\) give
\[
 \E_p^\pi\tau\ge\E_p^\pi t({Q_\tau^{\mathrm{ray}}})-t(q)
 =\int t(b)\,\mu(\dd b)-t(q).
\]
Thus a divergent integral rules out finite {mean time}.

\emph{Uniform prior.}
If \(\bar q=q_0\), then \(\mu\) is concentrated at \(q_0\) and immediate
stopping attains the bound. Otherwise, draw \(B\sim\mu\) independently
before observing and run
\(\delta\)-FTL {until \(Z_t\) first reaches the target GM level \(\zeta(B)\),
at time \(\sigma_B\) in \eqref{eq:gm-first-entry}}. Denote this policy by \(\pi_{\delta,B}\).
{For every \(b\in[q_0,1)\), the first hitting time \(\tau_b^{\pi_\delta}\) of confidence \(b\)} is almost surely finite by
\eqref{eq:election-bracket}, and hence so is \(\sigma_b\).
Thus \({Q_{\sigma_B}^{\mathrm{ray}}}=B\) almost surely for every \(0<\delta<q_0\),
even if \(\E t(B)=\infty\). When \(\E t(B)<\infty\), averaging the uniform
bound \eqref{eq:election-bracket} gives
\[
 \E t(B)\le\E_u^{\pi_{\delta,B}}\sigma_B\le\E T_\delta(B)
 \le\E t(B)+O_n(\delta)/{\mathsf{s}}.
\]
For each fixed \(b\), Lemma~\ref{lem:ray-closeness} implies that
\({P_{\sigma_b}}\) approaches {the set of one-leader posteriors} \(p^{b,i}\)
uniformly over realizations. Thus \(G({P_{\sigma_b}})\to\ell_G(b)\).
Bounded convergence over the {prescribed law \(\mu\)} proves the mean
loss assertion.

\emph{Starting farther along a ray.}
For \(q>q_0\), first observe the initial leader until its posterior
reaches one of two randomly chosen endpoints on its ray. If
\(\bar q=q\), the endpoints can be chosen so that the first point
reached already has the {prescribed law}. If \(\bar q>q\), we reserve
{some probability of reaching the uniform posterior \(u\).} In those realizations the uniform-prior construction supplies
the rest of the {prescribed distribution}.
Appendix~\ref{app:one-leader-prior} gives the choice of endpoints
and verifies the mean time and loss in both cases.
\end{proof}

For channel identification, starting at \(p^{q,i}\) saves the same
amount of time \(t(q)\) at every target confidence above \(q\).
{Reaching the GM level \(\zeta(b)\) can leave the actual confidence below
\(b\), in which case the posterior MAP error still exceeds \(1-b\).} Appendix~\ref{app:one-leader-prior} proves the following
extension of Theorem~\ref{thm:uniform}.

\begin{corollary}[Channel identification from a {one-leader prior}]\label{cor:ray}
Let \(\mathcal A\) be eligible with speed \({\mathsf{s}}\) and let \(p=p^{q,i}\).
For \(0<h\le 1-q\),
\[
 M^\star(h)=M_{\mathrm{a.s.}}^\star(h)
 =\frac{\MFTL(h)-\MFTL(1-q)}{{\mathsf{s}}}.
\]
\end{corollary}

{For a cost \(c>0\) per unit time,} the optimal {target confidence} remains \(b_c\)
from \eqref{eq:uniformvalue}, so it is optimal to stop immediately if
\(q\ge b_c\) (see \hyperref[pf:ray-map]{Appendix~\ref*{app:one-leader-prior}}).

What changes when the rivals of the initial leader have different
prior probabilities? We turn next to the case of three channels and
{an arbitrary full-support prior}. The three-channel
policy \(\pi_{{\varepsilon}}\) can switch channels
many times within each observation mode. It changes
mode at most once, from observing the leader to observing the runner-up.

\section{Proof of the three-channel scanning theorem}\label{n3:section}
We consider channel selection throughout. We first express the Bellman
equation in likelihood coordinates for any \(n\ge2\).
For \(n=3\), we construct its solution and verify the three-channel policy
\(\pi_{{\varepsilon}}\).

\subsection{The Bellman equation}
{Fix positive initial weights \(T\in(0,\infty)^n\)
and write \(S(T)\coloneqq\sum_i T_i\). Set \(T_0\coloneqq T\) and \(p\coloneqq T/S(T)\), with \(P_0=p\).
As observations arrive, the
weights become \(T_{t,i}\coloneqq T_i L_i(t)\), where \(L_i(t)\) is defined
in Appendix~\ref{app:observation-details}. By \eqref{eq:posterior-likelihood},
the posterior is \(P_t=T_t/S(T_t)\).} Define
\begin{align}
 B_c(T)&\coloneqq S(T)-\max_i T_i+c\Psi_n(T),
 \label{n3:stopping-obstacle}\\
 \Psi_n(T)&\coloneqq 2\sum_i(2T_i-S(T))\log T_i.
 \label{n3:potential}
\end{align}
Here \(E_{ii}\) denotes the second derivative in \(T_i\) with the
other weights fixed.

\begin{proposition}[The Bellman equation]\label{n3:verification}
For \(n\ge2\) and \(c>0\), suppose a sufficiently regular function%
\footnote{
Assume \(E\) is locally \(C^{1,1}\) and piecewise \(C^2\) on a
locally finite partition with piecewise smooth boundaries and
continuous one-sided second derivatives.
Assume the right-hand side of \eqref{n3:value-recovery} is bounded.
At each boundary point with \(E<B_c\), some \(i\) must have
\(E_{ii}=0\) in every adjacent limit.
We interpret \eqref{n3:approximate-selection} in all adjacent limits.}
\(E\) on \((0,\infty)^n\) satisfies, at every smooth point,
\begin{equation}\label{n3:transformed-bellman}
 \min\left\{B_c(T)-E(T),\;
 \min_i\frac12 T_i^2 E_{ii}(T)\right\}=0.
\end{equation}
Then, for every \(T\) with \(p=T/S(T)\), the optimal value is
\begin{equation}\label{n3:value-recovery}
 J_c^\star(p)=\frac{E(T)-c\Psi_n(T)}{S(T)}.
\end{equation}

Moreover, let \(0\le\varepsilon<c\). Consider any well-defined rule
that stops with \(B_c-E\le\varepsilon S\), declares a leader, and
until stopping observes only channels \(i\) satisfying
\begin{equation}\label{n3:approximate-selection}
 \frac{T_i^2 E_{ii}(T)}{2S(T)}\le\varepsilon.
\end{equation}
Its {mean time} is finite and its expected cost is at most
\((J_c^\star(p)+\varepsilon)/(1-\varepsilon/c)\).
\end{proposition}

\begin{proof}[Proof of Proposition~\ref{n3:verification}]
For stopping cost \(G\) {and cost \(c\) per unit time, the HJB equation}
for control and stopping~\cite[Ch.~7]{OksendalSulem} is
\begin{equation}\label{n3:bellman}
 \min\left\{G(p)-F(p),\;
 c+\min_i(\cA_iF)(p)\right\}=0,
\end{equation}
where \(\cA_i\) is the posterior generator for channel \(i\).

Write \(S\coloneqq S(T)\) and define
\[
 \widehat J_c(T)\coloneqq\frac{E(T)-c\Psi_n(T)}{S(T)}.
\]
We show that \(\widehat J_c(T)\) bounds every policy's expected
cost from below and that receivers can approach this bound.

While observing channel \(i\), only its likelihood weight moves,
with \(\dd T_{t,i}=T_{t,i}[(T_{t,i}/S(T_t))\dd t+\dd\widebar{W}_t]\)
by \eqref{eq:posterior-likelihood} and the innovation formula.
For the resulting generator \(\cL_i\), the product rule gives
\begin{equation}\label{n3:generator-potential-identities}
 S\cL_i\widehat J_c=\frac12 T_i^2(S\widehat J_c)_{ii},
 \qquad
 (\Psi_n)_{ii}=\frac{2S}{T_i^2}.
\end{equation}
For a function of the form \(F(T/S)\), we have
\(\cL_i[F(T/S)]=(\cA_iF)(T/S)\).
In likelihood coordinates, the two terms in \eqref{n3:bellman}
therefore take the form
\begin{equation}\label{n3:likelihood-residual}
 G(p)-\widehat J_c(T)=\frac{B_c(T)-E(T)}{S},
 \qquad
 c+\cL_i\widehat J_c(T)=\frac{T_i^2E_{ii}(T)}{2S}.
\end{equation}

For \(\sigma\coloneqq\tau\wedge t\), It\^o's formula%
\footnote{
First stop on leaving a compact subset of the positive orthant.
Smooth \(E\) locally with a nonnegative mollifier.
Its weak second derivatives are locally bounded, so the smoothed
drifts in \eqref{n3:likelihood-residual} are nonnegative and have
upper limit at most \(\varepsilon\) for a channel satisfying
\eqref{n3:approximate-selection}.
Pass to the limit in the inequalities by local boundedness,
then remove the cutoff using boundedness of \(\widehat J_c\)
and positivity of the weights on finite intervals.}
therefore gives
\begin{equation}\label{n3:verification-bounds}
 0\le
 \E_p^\pi[\widehat J_c(T_\sigma)+c\sigma]-\widehat J_c(T)
 \le\varepsilon\E_p^\pi\sigma.
\end{equation}
The lower bound holds for every policy by
\eqref{n3:transformed-bellman}.
Since \(\widehat J_c(T)\le G(T/S)\), letting \(t\to\infty\)
for each \(\pi\in\Pi\) gives
\(\widehat J_c(T)\le J_c^\star(p)\).

The upper bound follows from \eqref{n3:approximate-selection}
and gives
\((c-\varepsilon)\E_p^\pi\sigma
\le\widehat J_c(T)-\inf\widehat J_c\),
hence finite {mean time}.
For a rule satisfying both conditions in the proposition,
\(G({P_\tau})\le\widehat J_c(T_\tau)+\varepsilon\),
so its expected cost is at most
\(\widehat J_c(T)+\varepsilon+\varepsilon\E_p^\pi\tau\).
Since the expected cost is at least \(c\E_p^\pi\tau\), it follows that
\[
 \E_p^\pi[G({P_\tau})+c\tau]
 \le\frac{\widehat J_c(T)+\varepsilon}{1-\varepsilon/c}.
\]

To approach the lower bound, fix \(0<\varepsilon<c\) and stop
when \(B_c-E\le\varepsilon S\), declaring a leader.
Otherwise select a channel satisfying
\eqref{n3:approximate-selection} strictly, which exists by
\eqref{n3:transformed-bellman} and the boundary assumption.
When the strict inequality fails, select the next such channel
in cyclic order.
At a finite accumulation of switches, the limiting weights
would satisfy \(B_c-E\ge\varepsilon S>0\).
By the assumptions, one channel would satisfy the strict inequality
throughout a neighborhood of that limit.
The cyclic order would reach it within \(n\) switches,
a contradiction.
Letting \(\varepsilon\downarrow0\) proves
\eqref{n3:value-recovery} and the stated performance guarantee.
\end{proof}

\subsection{Constructing the three-channel candidate \texorpdfstring{\(\widehat E\)}{E-hat}}
We construct \(\widehat E\) using two boundary curves, and then verify the
Bellman equation \eqref{n3:transformed-bellman}.

We use the ratios \(x = T_{(1)}/T_{(3)}\) and \(y=T_{(2)}/T_{(3)}\)
from \eqref{n3:posterior-ratios}. Define the candidate by
\begin{equation}\label{n3:restore}
 \widehat E(T)\coloneqq T_{(3)}\mathcal E(x,y)-2cS(T)\log T_{(3)}.
\end{equation}
The normalized function \(\mathcal E(x,y)=\widehat E(x,y,1)\) uses the
curves \(x=H_L(y)\) and \(y=H_R(x)\),
which we define below in \eqref{n3:leader-ode}--\eqref{n3:runner-asymptote}.
The subscripts \(L\) and \(R\) refer to the leader coordinate \(x\) and
the runner-up coordinate \(y\), respectively.
With \(x_*,y_*\) specified below, define \(\mathcal E\) on \(1\le y\le x\) by
\begin{subequations}\label{n3:pieces}
\begingroup
\newcommand{\BranchNumber}[1]{\refstepcounter{equation}\label{#1}\textup{(\theequation)}}
\begin{center}
\(\displaystyle
\mathcal E(x,y)\coloneqq
\left\{\begin{array}{@{}l@{\qquad}l@{\qquad}r@{}}
 \mathcal E_L(x,y),           & y<y_*,\quad x<H_L(y),  & \BranchNumber{n3:case-leader}\\
 \alpha xy+\beta(x+y)+\gamma, & y\ge y_*,\quad x\le x_*, & \BranchNumber{n3:case-polynomial}\\
 \mathcal E_R(x,y),           & x>x_*,\quad y>H_R(x),  & \BranchNumber{n3:case-runner}\\
 \mathcal B(x,y),             & \text{otherwise}.      & \BranchNumber{n3:case-stopping}
\end{array}\right.
\)
\end{center}
\endgroup
\end{subequations}
In \eqref{n3:case-stopping}, \(\mathcal B(x,y)\coloneqq B_c(x,y,1)\) is the stopping cost,
\begin{equation}\label{n3:obstacle}
 \mathcal B(x,y)=y+1+
 2c\bigl[(x-y-1)\log x+(y-x-1)\log y\bigr].
\end{equation}
In \eqref{n3:case-leader}--\eqref{n3:case-runner}, affinity in \(x\) or
\(y\) gives a zero second derivative in \eqref{n3:transformed-bellman}.
Write \(\mathcal B_x,\mathcal B_y\) for its partial derivatives.
For fixed \(y\), \(\mathcal E_L(x,y)\) is the tangent line to
\(\mathcal B(x,y)\) at \(x=H_L(y)\). For fixed \(x\), \(\mathcal E_R(x,y)\)
is the tangent line to \(\mathcal B(x,y)\) at \(y=H_R(x)\).
\begin{equation}\label{n3:leader-tangent}
 \mathcal E_L(x,y)\coloneqq\mathcal B(H_L(y),y)+(x-H_L(y))\mathcal B_x(H_L(y),y),
\end{equation}
\begin{equation}\label{n3:runner-tangent}
 \mathcal E_R(x,y)\coloneqq\mathcal B(x,H_R(x))+(y-H_R(x))\mathcal B_y(x,H_R(x)).
\end{equation}
We choose \(\alpha,\beta,\gamma\) by matching the value and gradient of
\(\alpha xy+\beta(x+y)+\gamma\) to those of \(\mathcal B\) at \((x_*,y_*)\), giving
\begin{equation}\label{n3:coefficients}
 \begin{aligned}
 \alpha&\coloneqq\frac{\mathcal B_y(x_*,y_*)-\mathcal B_x(x_*,y_*)}{x_*-y_*},\\
 \beta&\coloneqq\mathcal B_x(x_*,y_*)-\alpha y_*,\\
 \gamma&\coloneqq\mathcal B(x_*,y_*)-\alpha x_* y_*-\beta(x_*+y_*).
 \end{aligned}
\end{equation}
It remains to determine \(H_L\) and \(H_R\) and to verify the resulting candidate.

\noindent\textbf{Equations for \(H_L\) and \(H_R\).}
Appendix~\ref{n3:curve-derivation} derives the two ODEs from symmetry at a tie.
Set \(\lambda\coloneqq(2c)^{-1}\). For \(y\ge1\), \(H_L\) satisfies
\begin{equation}\label{n3:leader-ode}
 H_L'(y)=\frac{H_L(y)^2}{(H_L(y)-y)(H_L(y)+y+1)}
 \left[\lambda-2\log\frac{H_L(y)}y-\frac1y+\frac1{H_L(y)}\right].
\end{equation}
Its initial value is \(H_L(1)=a\), where \(a>1\) is the unique solution of
\begin{equation}\label{n3:leader-seed}
 \frac a2+\frac32-\frac2a+2\log a=\lambda.
\end{equation}
For \(x>0\), \(H_R\) satisfies
\begin{equation}\label{n3:runner-ode}
 H_R'(x)=\frac{H_R(x)^2}{(x-H_R(x))(x+H_R(x)+1)}
 \left[\lambda-2\log\frac{x}{H_R(x)}+\frac1x-\frac1{H_R(x)}\right],
\end{equation}
with the boundary condition at infinity
\begin{equation}\label{n3:runner-asymptote}
 \lim_{x\to\infty}\frac{H_R(x)}x=r_\infty\in(0,1),\qquad
 r_\infty^{-1}-r_\infty-2\log r_\infty=\lambda.
\end{equation}
By Lemma~\ref{n3:curve-estimates}, the curves intersect at a unique point
\((x_*,y_*)\) satisfying \(x_*=H_L(y_*)\) and \(y_*=H_R(x_*)\), as in
\eqref{n3:junction}. Both curves are strictly increasing on the ranges
used in \eqref{n3:pieces}, so \(H_L(y)<x_*\) for \(1\le y<y_*\) and
\(H_R(x)>y_*\) for \(x>x_*\).

\begin{lemma}[Bellman conditions for the candidate]\label{n3:candidate-check}
The candidate \(\widehat E(T)\) defined in \eqref{n3:restore} satisfies
the Bellman equation \eqref{n3:transformed-bellman} and the
regularity conditions of Proposition~\ref{n3:verification} with \(n=3\).
\end{lemma}

\begin{proof}[Proof of Lemma~\ref{n3:candidate-check}]
\label{n3:proof-candidate}
By symmetry, assume \(T_1\ge T_2\ge T_3\).

For the stopping region, we first show that
\(\widehat E(T)\le B_c(T)\) for all \(T\), with equality if and
only if \eqref{n3:stopping-rule} holds.
By \eqref{n3:stopping-obstacle}, \eqref{n3:potential} and
\eqref{n3:restore},
\[
 B_c(T)-\widehat E(T)
 =T_3\bigl(\mathcal B(x,y)-\mathcal E(x,y)\bigr).
\]
From \eqref{n3:obstacle},
\begin{equation}\label{n3:convex-obstacle}
 \mathcal B_{xx}(x,y)=\frac{2c(x+y+1)}{x^2}>0,\qquad
 \det\nabla^2\mathcal B(x,y)
 =\frac{4c^2(2x+2y+1)}{x^2y^2}>0.
\end{equation}
Thus \(\mathcal B\) is strictly convex and lies strictly above
the tangents \eqref{n3:leader-tangent} and \eqref{n3:runner-tangent}
in regions \eqref{n3:case-leader} and \eqref{n3:case-runner},
respectively.

In \eqref{n3:case-polynomial}, \eqref{n3:coefficients} gives
\begin{equation}\label{n3:tangent-bound}
 \begin{aligned}
 \mathcal E(x,y)
 &=\mathcal B(x_*,y_*)+\mathcal B_x(x_*,y_*)(x-x_*)
   +\mathcal B_y(x_*,y_*)(y-y_*)\\
 &\quad+\alpha(x-x_*)(y-y_*)\\
 &\le\mathcal B(x,y).
 \end{aligned}
\end{equation}
Indeed, \(x\le x_*\), \(y\ge y_*\), and \(\alpha>0\) by
Lemma~\ref{n3:curve-estimates}, so the last term is nonpositive.
Strict convexity gives strict inequality except at \((x_*,y_*)\).

Hence \(\widehat E(T)=B_c(T)\) precisely when
\((x,y)=(x_*,y_*)\) or \eqref{n3:case-stopping} holds.
By monotonicity of the boundary functions, these conditions
are equivalent to \eqref{n3:stopping-rule}.

For the observation terms in \eqref{n3:transformed-bellman},
we show that all three diagonal second derivatives are nonnegative
and that at least one vanishes throughout the continuation region.
By \eqref{n3:restore} and
\eqref{n3:leader-tangent}--\eqref{n3:coefficients},
we have in the respective interiors
\begin{equation}\label{n3:zero-derivatives}
 \begin{aligned}
 \widehat E_{11}(T)&=0
 &&\text{in \eqref{n3:case-leader}},\\
 \widehat E_{11}(T)=\widehat E_{22}(T)&=0
 &&\text{in \eqref{n3:case-polynomial}},\\
 \widehat E_{22}(T)&=0
 &&\text{in \eqref{n3:case-runner}}.
 \end{aligned}
\end{equation}
Lemma~\ref{lem:candidate} establishes the nonnegativity of
the remaining diagonal second derivatives and verifies the
regularity conditions of Proposition~\ref{n3:verification}.

In the interior of the stopping region,
\eqref{n3:stopping-obstacle} and
\eqref{n3:generator-potential-identities} give
\[
 \frac12 T_i^2\widehat E_{ii}(T)=cS(T)>0,
 \qquad i=1,2,3.
\]
Thus \eqref{n3:transformed-bellman} holds in each interior and,
by continuity, at every smooth boundary point.
\end{proof}

\begin{proof}[Proof of Theorem~\ref{n3:optimality}]
\label{n3:proof-optimality}
By Lemma~\ref{n3:candidate-check}, the candidate \(\widehat E\)
satisfies the conditions of Proposition~\ref{n3:verification}.
Applying \eqref{n3:value-recovery} at \(T=p\), where \(S=1\),
gives \eqref{n3:optimal-value}.
Moreover, the proof of Lemma~\ref{n3:candidate-check} shows that
\(\widehat E=B_c\) precisely in the stopping region
\eqref{n3:stopping-rule}.

Under the proposed policy \(\pi_{{\varepsilon}}\), the observed channel
\(i\) satisfies, until stopping,
\begin{equation}\label{n3:policy-curvature}
 0\leq\frac{T_i^2}{2S(T)}\widehat E_{ii}(T)
 \leq{\eta_\varepsilon},
\end{equation}
where \({\eta_\varepsilon}\to0\) as \({\varepsilon}\downarrow0\),
by Lemma~\ref{lem:candidate}.

For sufficiently small \({\varepsilon}\), \({\eta_\varepsilon}<c\).
Since the policy stops when \(\widehat E(T)=B_c(T)\),
\eqref{n3:policy-curvature} and Proposition~\ref{n3:verification} give
\begin{equation}\label{n3:policy-optimality}
 J_c^\star(p)
 \le \E_p^{\pi_{{\varepsilon}}}[G({P_\tau})+c\tau]
 \le \frac{J_c^\star(p)+{\eta_\varepsilon}}{1-{\eta_\varepsilon}/c}.
\end{equation}
Letting \({\varepsilon}\downarrow0\) proves the claim.

\end{proof}

\appendices
\section{Mathematical preliminaries}\label{app:general-preliminaries}
We derive the posterior update and the dynamics of the posterior GM.
We then prove convexity of the GM time label and the extremal property
of one-leader posteriors at a fixed GM level.

\subsection{Observation noise, innovation, and the posterior update}\label{app:observation-details}

\emph{Noise in an adaptive linear measurement.}
For a predictable unit-norm action \(a_t\) of policy \(\pi\), the observation increment \(\dd Y_t=a_t^\top\dd X_t\) has drift \(\mu_{t,H}\) and noise \(\dd W_t=\sum_i a_{t,i}\dd B_i(t)\). Conditional on \(H=i\), the channel noises remain Brownian because they are independent of \(H\). The measurement weights depend only on the receiver's past observations and its own independent randomness. Thus \(W\) is a continuous martingale under each conditional law and hence under the prior mixture in the full filtration, which includes \(H\) for the analysis. To identify \(W\) as standard Brownian motion, we compute its quadratic variation. Independence of the channel noises gives \([W]_t=\int_0^t\|a_s\|_2^2\dd s=t\). Lévy's characterization then shows that the noise \(W\) in \eqref{eq:model} is standard Brownian noise.

The true observation drift is \(\mu_{t,H}\). Conditional on \(H=i\), the
drift is \(\mu_{t,i}\). Under the prior mixture, the receiver's predicted
drift is the posterior average
\[
 \bar\mu_t=\E_p^\pi[\mu_{t,H}\mid\mathcal F_t]=\sum_i {P_{t,i}}\mu_{t,i}.
\]
We relate these observation laws by changing measure from the common
noise-only law, under which \(Y\) is Brownian.

\emph{Bounded-drift change of measure.}
Let \(\Gamma\) be Brownian under \(\Pp\) in the filtration
\((\mathcal F_t)\), and let \(\theta\) be a bounded predictable scalar
process. Boundedness ensures Novikov's condition on every finite horizon,
and \(L^\theta\) is a positive martingale of mean one. The changed law
\(\Pp^\theta\) has Radon--Nikodym derivative \(L^\theta(T)\) on
\(\mathcal F_T\), where
\begin{equation}\label{eq:girsanov-density}
 \begin{aligned}
 L^\theta(t)&\coloneqq
 \exp\left\{\int_0^t\theta_s\dd\Gamma_s
             -\frac12\int_0^t\theta_s^2\dd s\right\},\\
 \left.\frac{\dd\Pp^\theta}{\dd\Pp}\right|_{\mathcal F_T}&=L^\theta(T).
 \end{aligned}
\end{equation}
By Girsanov's theorem, \(\Gamma_t-\int_0^t\theta_s\dd s\) is Brownian
under \(\Pp^\theta\) in \((\mathcal F_t)\) on
\([0,T]\)~\cite[Sec.~3.5, Th.~5.1 and Cor.~5.13]{KS}. The martingale
property makes the changed laws agree on overlapping horizons.

\emph{Priors on faces of the simplex.}
If some prior probabilities are zero, restrict the hypotheses and each feasible drift vector to the channels with positive prior probability. The other channels contribute only independent noise, which the receiver can generate itself. The observation noise retains unit variance rate. If only one hypothesis remains, stopping immediately is optimal.

We apply the change of measure to each remaining hypothesis and obtain the posterior by Bayes' rule.
{Let \(p\) be a full-support initial prior, and let} \(a_t\) be a bounded predictable action process.
{Let \(\Pp_0\) denote the joint law of the receiver's
random seed \(\xi\) and observation process \(Y\) under the same measurement
rule when all channels contain only noise. Under \(\Pp_0\), \(Y\) is standard Brownian motion.}
Define \(L_i(t)\) as the likelihood under hypothesis \(i\) relative to the
noise-only law \(\Pp_0\), and \(S(t)\) as the sum of the likelihoods weighted
by the prior,
\[
 L_i(t)\coloneqq\exp\left\{\int_0^t \mu_{s,i}\dd Y_s
                       -\frac12\int_0^t \mu_{s,i}^2\dd s\right\},\qquad
 S(t)\coloneqq\sum_i {p_i}L_i(t).
\]
The predicted observation drift and the innovation are
\[
 \bar\mu_t\coloneqq\sum_i {P_{t,i}}\mu_{t,i},\qquad
 \widebar{W}_t\coloneqq Y_t-\int_0^t\bar\mu_s\dd s.
\]

Taking \(\Gamma=Y\) under the noise-only law \(\Pp_0\) and
\(\theta_s=\mu_{s,i}\) in \eqref{eq:girsanov-density} gives the conditional
density \(L_i(t)\) for hypothesis \(i\). Averaging these likelihoods with
the prior weights gives the mixture density \(S(t)\), and Bayes' rule gives
\begin{equation}\label{eq:posterior-likelihood}
 {P_{t,i}}=\frac{{p_i}L_i(t)}{S(t)}.
\end{equation}
Since \({p_i}>0\) and \(L_i(t)>0\), every posterior coordinate remains
positive at finite times.

Under \(\Pp_0\), \(Y\) is Brownian and \(\dd[Y]_t=\dd t\). Applying
It\^o's formula to the exponential defining \(L_i(t)\) gives
\[
 \begin{aligned}
 \dd L_i(t)
 &=L_i(t)\left(\mu_{t,i}\dd Y_t-\tfrac12\mu_{t,i}^2\dd t\right)
   +\tfrac12L_i(t)\mu_{t,i}^2\dd t\\
 &=L_i(t)\mu_{t,i}\dd Y_t.
 \end{aligned}
\]
Summing with the prior weights gives
\(\dd S(t)=S(t)\bar\mu_t\dd Y_t\).
Since \(S(0)=1\), It\^o's formula for \(\log S\) gives
\(S(t)=L^{\bar\mu}(t)\) with \(\Gamma=Y\). Applying Girsanov's theorem
with the density in \eqref{eq:girsanov-density} shows that \(\widebar{W}\)
is Brownian in the receiver's filtration under the mixture law.

\begin{proof}[Proof of Lemma~\ref{lem:filter-explicit}]
Applying It\^o's formula to \eqref{eq:posterior-likelihood} and using
\(\dd[Y]_t=\dd t\) gives
\[
 \begin{aligned}
 \dd {P_{t,i}}
 &={p_i}\left(\frac{\dd L_i(t)}{S(t)}-\frac{L_i(t)}{S(t)^2}\dd S(t)
       -\frac{\dd[L_i,S]_t}{S(t)^2}+\frac{L_i(t)}{S(t)^3}\dd[S]_t\right)\\
 &={P_{t,i}}(\mu_{t,i}-\bar\mu_t)\dd Y_t
   +{P_{t,i}}(\bar\mu_t^2-\mu_{t,i}\bar\mu_t)\dd t.
 \end{aligned}
\]

The definition of the innovation gives
\[
 \dd Y_t=\bar\mu_t\dd t+\dd\widebar{W}_t.
\]
Substituting this into the It\^o expression for \(\dd {P_{t,i}}\) gives
\[
 \begin{aligned}
 \dd {P_{t,i}}
 &={P_{t,i}}(\mu_{t,i}-\bar\mu_t)\dd\widebar{W}_t
   +{P_{t,i}}\bigl[(\mu_{t,i}-\bar\mu_t)\bar\mu_t+\bar\mu_t^2-\mu_{t,i}\bar\mu_t\bigr]\dd t\\
 &={P_{t,i}}(\mu_{t,i}-\bar\mu_t)\dd\widebar{W}_t.
 \end{aligned}
\]
Collecting the coordinates gives the vector posterior equation
\(\dd {P_t}=C({P_t})a_t\dd\widebar{W}_t\).
The drift is zero, as expected for conditional probabilities. All
coordinates share the same scalar innovation, giving the instantaneous
covariance matrix \((C({P_t})a_t)(C({P_t})a_t)^\top\).

\end{proof}

Let \(({P_t},\widebar{W}_t)_{t\ge0}\) be a weak solution of the posterior equation \eqref{eq:filter} on a
filtered probability space, with the same initial prior \({p}\) and with \({P_t}\) in the simplex.
To recover the observation model, set \(\dd Y_t=\dd\widebar{W}_t+\bar\mu_t\dd t\).
For each \(i\), the bounded martingale \({P_{t,i}}/{p_i}\) gives the density of
the law under \(H=i\) through time \(t\). Girsanov's theorem with
\(\Gamma=\widebar{W}\) and \(\theta_t=\mu_{t,i}-\bar\mu_t\) in
\eqref{eq:girsanov-density} gives \(\dd Y_t=\mu_{t,i}\dd t+\dd W_t^{(i)}\),
where \(W^{(i)}\) is Brownian under that law. Combining the conditional
laws with weights \({p_i}\) gives the observation model
\[
 H\sim {p},\qquad \dd Y_t=\mu_{t,H}\dd t+\dd W_t,
\]
where \(W=W^{(H)}\) is Brownian in the filtration enlarged by \(H\).
The mixture density is \(\sum_i {p_i}[{P_{t,i}}/{p_i}]=1\), and Bayes' rule
recovers \({P_{t,i}}\) as the posterior probability of \(H=i\).

To see how the receiver recovers this posterior from its observations and actions, subtract
the log-posterior equations and substitute
\(\dd\widebar{W}_t=\dd Y_t-\bar\mu_t\dd t\). This gives
\[
 \dd\log\frac{{P_{t,i}}}{{P_{t,j}}}
 =(\mu_{t,i}-\mu_{t,j})\dd Y_t-\frac12(\mu_{t,i}^2-\mu_{t,j}^2)\dd t.
\]
The known prior fixes the initial odds. The observations and the
chosen actions then determine the posterior.

\begingroup
\phantomsection\label{pf:posterior-gm-dynamics}
\begin{proof}[Proof of Lemma~\ref{lem:posterior-gm-dynamics}]
By~\eqref{eq:posterior-likelihood},
{a full-support prior keeps all posterior coordinates} positive at finite times.
Let \(c_t\coloneqq {\mathsf{P}}a_t\) be the centered drift vector and
\(\mu_t\coloneqq {P_t}\cdot c_t\). Since \(C({P_t})\one=0\), the posterior
update \eqref{eq:filter} has noise coefficient \(C({P_t})c_t\). Applying
It\^o's formula to each \(\log {P_{t,i}}\) gives
\[
 \begin{aligned}
 \dd\log {P_{t,i}}
 &=-\frac{[{P_{t,i}}(c_{t,i}-\mu_t)]^2}{2{P_{t,i}}^2}\dd t
   +\frac{{P_{t,i}}(c_{t,i}-\mu_t)}{{P_{t,i}}}\dd\widebar{W}_t\\
 &=-\frac12(c_{t,i}-\mu_t)^2\dd t
   +(c_{t,i}-\mu_t)\dd\widebar{W}_t.
 \end{aligned}
\]
Since \(\log Z_t=\frac1n\sum_i\log {P_{t,i}}\) and \(\sum_i c_{t,i}=0\),
averaging over \(i\) gives
\[
 \dd\log Z_t=-\tfrac12(\|c_t\|_2^2/n+\mu_t^2)\dd t
              -\mu_t\dd\widebar{W}_t.
\]
Applying It\^o's formula to \(Z_t=\exp(\log Z_t)\) adds \(Z_t\mu_t^2/2\)
to the drift, canceling the term \(-Z_t\mu_t^2/2\). Substituting
\(c_t={\mathsf{P}}a_t\) and \(\mu_t={P_t}\cdot {\mathsf{P}}a_t\) yields
\[
 \dd Z_t=-\frac{Z_t\|{\mathsf{P}}a_t\|_2^2}{2n}\dd t
         -Z_t({P_t}\cdot {\mathsf{P}}a_t)\dd\widebar{W}_t .
\]
\end{proof}
\endgroup

\subsection[The GM time label]{The {GM time label}}\label{app:time-curve}
{
\begin{proof}[Proof of Lemma~\ref{lem:target-curvature}]
Recall from \eqref{eq:gm-time} that
\(\mathcal H(\zeta(q))=F(q)\).
Since \(F\) is strictly increasing and \(\zeta\) is strictly
decreasing on \([q_0,1)\), \(\mathcal H\) is strictly decreasing,
with \(\mathcal H(z_0)=0\).

To establish convexity, introduce
\(\rho\coloneqq(n-1)q/(1-q)\).
Substituting \(q=\rho/(\rho+n-1)\) into
\eqref{eq:ray-gm} and \eqref{eq:Mclosed} gives
\begin{equation}\label{eq:ftl-gm-odds}
 z=\frac{\rho^{1/n}}{\rho+n-1},\qquad
 \mathcal H(z)=
 \frac{2[(n-2)(\rho-1)+(\rho-n+1)\log\rho]}
 {\rho+n-1}.
\end{equation}
Differentiating twice with respect to \(z\) using the chain rule
yields
\[
 \mathcal H''(z)=
 \frac{2n\rho(\rho+n-1)}{(n-1)z^2}
 \frac{\rho-\rho^{-1}-2\log\rho}{(\rho-1)^3}.
\]
Since
\[
 \rho-\rho^{-1}-2\log\rho
 =\int_1^\rho\frac{(s-1)^2}{s^2}\dd s,
\]
we have, for every \(\rho>1\),
\[
 \frac{1}{3\rho^2}
 \le
 \frac{\rho-\rho^{-1}-2\log\rho}{(\rho-1)^3}
 \le\frac13.
\]
Thus \(\mathcal H''(z)>0\), proving strict convexity.
Moreover, as \(\rho\downarrow1\), or equivalently \(z\uparrow z_0\),
\[
 \mathcal H''(z)\longrightarrow\frac{2n^4}{3(n-1)}.
\]
The finite limit of \(\mathcal H''\) also implies a finite left
limit of \(\mathcal H'\), giving the desired \(C^2\) extension
at \(z_0\).
\end{proof}
}

\subsection{Extremizers on a surface of constant GM}\label{app:level-geometry}
{
\begin{proof}[Proof of Lemma~\ref{lem:geometry}]
For \(q=q_0\), the surface \(\mathcal P(q_0)\) consists only of \(u\).
Suppose \(q>q_0\) and fix \(p\in\mathcal P(q)\). Writing
\(m=\max_i p_i\), AM--GM on the remaining coordinates gives
\(\zeta(q)=z(p)\le\zeta(m)\) by~\eqref{eq:ray-gm}.
Since \(\zeta\) is strictly decreasing, \(m\le q\).

Choose \(A,B,C\) so that
\[
 D(x)\coloneqq f(x)-A-Bx-C\log x,\qquad D(s)=D'(s)=D(q)=0.
\]
This is possible since the first two conditions leave
\((q-s)/s-\log(q/s)>0\) as the coefficient of \(C\) in \(D(q)\).
By Rolle's theorem, \(D'\) vanishes somewhere in \((s,q)\).
Since \(D'(s)=0\), a second application gives \(D''(t)=0\)
for some \(t\in(s,q)\). Now \(x^2D''(x)=x^2f''(x)+C\) is strictly
increasing, so \(D\) is strictly concave on \((0,t]\) and strictly
convex on \([t,q]\). The tangent at \(s\) gives \(D(x)<0\) on
\((0,t]\) except at \(s\). Since \(D(t)<0=D(q)\), convexity gives
\(D(x)<0\) also on \((t,q)\).

The vectors \(p\) and \((q,s,\ldots,s)\) have the same sum and product.
Thus the constant, linear and logarithmic terms cancel, giving
\[
 \sum_{i=1}^n f(p_i)-f(q)-(n-1)f(s)=\sum_{i=1}^n D(p_i)\le0.
\]
Equality holds exactly when every \(p_i\) belongs to \(\{s,q\}\).
Since \(\sum_i p_i=q+(n-1)s\) and \(q>s\), exactly one coordinate
then equals \(q\).
\end{proof}
}

\section{Uniform-prior optimality and extensions}\label{app:uniform-details}
We first show how close the posterior under \(\delta\)-FTL stays to
the one-leader rays. We then give the proofs for general posterior
losses, the Shannon information frontier, and one-leader priors.

\subsection{The posterior under \texorpdfstring{\(\delta\)}{delta}-FTL}\label{app:leader-construction}
The mean-time bound in Section~\ref{sec:uniform-attainment} suffices
for MAP error. For general losses, Sections~\ref{sec:losses}
and~\ref{sec:rayextension} also use the following bound on the
posterior throughout the observation process.

\begin{lemma}[Proximity to a one-leader posterior]\label{lem:ray-closeness}
Under the observation rule of Definition~\ref{def:elections}, every
coordinate at an election belongs to
\([q_0-\delta,q_0+(n-1)\delta]\).
Whenever \({P_t}\in\mathcal P(b)\) and \(i\) is the elected channel,
\(\|{P_t}-p^{b,i}\|_\infty=o_n(1)\) as \(\delta\downarrow0\), uniformly
over \(q_0\le b<1\) and all realizations.
\end{lemma}

\begin{proof}
Write \(\ell=q_0-\delta\) and consider a term starting with elected
probability \(r\ge q_0\).
All rivals have the same observation drift, so their posterior ratios
remain constant by \eqref{eq:filter}. If the term ends in a switch,
each rival's posterior has therefore been multiplied by
\((1-\ell)/(1-r)>1\), while the outgoing channel's posterior is \(\ell\).
{Starting from the uniform prior,} induction shows that at each election all
posterior probabilities are at least \(\ell\) and hence at most
\(1-(n-1)\ell=q_0+(n-1)\delta\). The outgoing channel is then the
unique least likely channel, and the rivals retain their order. With
the prescribed tie breaking, the elections therefore cycle through
\(1,2,\ldots,n\).

If \(i\) is elected at time \(S_k\), the share of rival \(j\) in the
total rival probability is \(w_j={P_{S_k,j}}/(1-r)\). The election bounds
give \(w_j=1/(n-1)+O_n(\delta)\), uniformly over elections.
Throughout the term, \({P_{t,j}}=(1-R_t)w_j\), where \(R_t={P_{t,i}}\).
With \(x=\max\{R_t,q_0\}\) we have \(|x-R_t|\le\delta\), so
\(\|{P_t}-p^{x,i}\|_\infty=O_n(\delta)\).

Extend \(\zeta\) in \eqref{eq:ray-gm} to \(1\) by \(\zeta(1)=0\)
and put \(p^{1,i}=e_i\). The map \(p\mapsto\zeta^{-1}(z(p))\) is
uniformly continuous on the closed simplex. If \({P_t}\in\mathcal P(b)\),
it takes the values \(b\) at \({P_t}\) and \(x\) at \(p^{x,i}\).
Thus \(|b-x|=o_n(1)\) uniformly, giving the claim.
\end{proof}

\subsection{Proofs for criteria beyond error probability}\label{app:terminal-losses}

\phantomsection\label{pf:entropy-geometry}

\begin{proof}[Ray-minimality of the losses in Section~\ref{sec:level-law}]
On the surface \(\mathcal P(q)\) of \eqref{eq:gm-level}, the GM equals the ray value \(\zeta(q)\) of \eqref{eq:ray-gm}. For MAP error \(1-\max_j p_j\) and min-entropy \(-\log\max_j p_j\), it suffices to maximize the largest coordinate on that surface. Write \(m=\max_j p_j\). The remaining \(n-1\) coordinates sum to \(1-m\), so AM--GM bounds their product by \(((1-m)/(n-1))^{n-1}\). Thus \(\zeta(q)\le\zeta(m)\). Since \(\zeta\) is strictly decreasing, \(m\le q\), with equality exactly when all remaining coordinates are equal, as at \(p^{q,i}\).

For finite entropy orders, apply Lemma~\ref{lem:geometry} with
\[
 f_\alpha(x)=\frac{x^\alpha-x}{\alpha-1}\quad(\alpha>0,\ \alpha\ne1),
 \qquad f_1(x)=x\log x=\lim_{\alpha\to1} f_\alpha(x).
\]
For \(\alpha\ne1\), maximizing \(\sum_i f_\alpha(p_i)=(\sum_i p_i^\alpha-1)/(\alpha-1)\) minimizes \(\mathsf H_\alpha(p)\) on either side of one. For \(\alpha=1\), \(\sum_i f_1(p_i)=-\mathsf H(p)\). For all \(\alpha>0\), including one, \(x^2 f_\alpha''(x)=\alpha x^\alpha\) is strictly increasing. This proves ray-minimality in Definition~\ref{def:level-loss}
for Shannon and R\'enyi entropies. For erasure, taking the minimum
of the {posterior MAP error} and the constant \(\rho\) preserves this condition.
\end{proof}

At fixed confidence \(b\), replacing the rival probabilities by their common
average cannot decrease Shannon entropy by concavity. For order \(0<\alpha<1\) it increases \(\sum_j p_j^\alpha\) by concavity, and for \(\alpha>1\) it decreases that sum by convexity. Both changes can only increase the corresponding R\'enyi entropy, and order infinity depends only on the maximum. Hence stopping at confidence \(b\) ensures \(\mathsf H_\alpha({P_\tau})\le\mathsf H_\alpha(p^{b,i})\) per realization. The entropy \(\mathsf H_\alpha(p^{b,i})\) decreases strictly for \(b>q_0\) because transferring mass from each smaller rival to the larger leader strictly decreases each finite positive-order entropy, and \(-\log b\) decreases as well. Thus \eqref{eq:loss-single-threshold} applies, and {the target
confidence itself meets} the {per-realization loss constraint} for every \(\delta\). At any finite stopping time all posterior coordinates are positive, so the entropy remains positive.

\phantomsection\label{pf:loss-guarantees}
\begin{proof}[Proof of \eqref{eq:loss-budget-price}]
For a mean-time budget \(m\ge0\), the bounds in \eqref{eq:joint-ray-bounds}
give \(L_G^\star(m)\ge\inf_{B:\,\E t(B)\le m}\E\ell_G(B)\).
Conversely, draw any such \(B\) independently before observing and run
\(\delta\)-FTL to confidence \(B\). The uniform time bound in the
proof of Theorem~\ref{thm:randomized-ftl} gives
\(m_\delta\coloneqq\E T_\delta(B)\to\E t(B)\le m\).
{For each fixed target confidence} the loss converges uniformly over realizations,
so bounded convergence gives mean loss tending to \(\E\ell_G(B)\).
If \(m_\delta>m>0\), run the policy with probability \(m/m_\delta\)
and stop immediately otherwise. This meets the budget and leaves
the limiting mean loss unchanged, since the probability of this
additional immediate stop tends to zero. For \(m=0\) stop immediately.

Equivalently, \(L_G^\star(m)=(\operatorname{conv}f)(m)\), where
\(f(x)\coloneqq\ell_G(t^{-1}(x))\) for \(x\ge0\).
Since \(f\) is bounded, its lower convex envelope is nonincreasing
on \([0,\infty)\). With \(X=t(B)\), Jensen's inequality gives
\[
 \E f(X)\ge(\operatorname{conv}f)(\E X)
 \ge(\operatorname{conv}f)(m)
 \qquad\text{if }\E X\le m.
\]
Conversely, finite mixtures with \(\E X=m\) approach
\((\operatorname{conv}f)(m)\) by definition.
For strictly decreasing \(\ell_G\), the function \(f\) is the inverse
of \(M_{G,\mathrm{a.s.}}^\star\) by \eqref{eq:loss-single-threshold}.
A strictly decreasing function is convex exactly when its inverse
is convex. Thus convexity of \(f\) also characterizes equality of
the minimum mean times under the average and per-realization loss constraints for all interior targets.

{For a cost \(c>0\) per unit time, every policy} has expected cost at least
\(\E[\ell_G(B)+c\,t(B)]\) for \(B\) with the law of \({Q_\tau^{\mathrm{ray}}}\).
The function \(b\mapsto\ell_G(b)+c\,t(b)\) is continuous and tends
to infinity as \(b\uparrow1\), so it has a minimizer.
By the fixed-confidence argument in the proof of
Theorem~\ref{thm:randomized-ftl}, \(\delta\)-FTL {with any such
target confidence approaches} this minimum.
\end{proof}

For \(h>G(u)\), both loss constraints are met immediately by
taking \(B=q_0\), so both minimum mean times are zero. The lower endpoint
\(h=\inf_b\ell_G(b)\) may be infeasible. For example, zero MAP error
is impossible in finite time. The same results apply to a reward
whose negative satisfies the condition on \(G\).

{\emph{Worst-channel criterion.}}
Under the assumptions of Theorem~\ref{thm:randomized-ftl}, fix
\(h>\inf_b\ell_G(b)\). Suppose we require
\(\E_u^\pi[G({P_\tau})\mid H=i]\le h\) for every \(i\), computing the
posterior throughout with the uniform prior \(u\). The minimum
worst-channel {mean time} is \(M_G^\star(h)\), even if \(G\) is
asymmetric away from the one-leader rays.

Averaging over \(i\) gives the lower bound. For \(h\ge G(u)\),
stop immediately.
Otherwise, use {the two target confidences from the proof} of
\eqref{eq:loss-envelope}. Randomly permute the channels before observing
and evaluate \(G\) in the original labeling. The conditional mean
times are then equal. For {each of the two target confidences \(b\)}, the
stopped loss converges uniformly over realizations to \(\ell_G(b)\)
regardless of the permutation, since all \(p^{b,i}\) have the same loss.
{The target confidence is independent of the true channel}.
Consequently each conditional mean loss tends to \(\E\ell_G(B)<h\),
so all channelwise constraints hold for sufficiently small \(\delta\).

Section~\ref{sec:level-law} bounds the probability of a wrong declaration
under each channel. More generally, suppose the receiver makes a report
at stopping and \(G({P_\tau})\) is the minimum expected loss of a report
given \(\mathcal F_\tau\). Averaging the channelwise loss bounds gives
\(M_G^\star(h)\) as a lower bound on the worst-channel {mean time}.
If relabeling preserves the available reports and their losses, the
receiver can attain the same infimum by randomly permuting the channels
and undoing the permutation on an optimal report. For log loss this
permutes the coordinates of the reported distribution, and for channel
identification with erasure it leaves the erasure symbol fixed.

\phantomsection\label{pf:ray-minimal-scope}
\emph{Is ray-minimality necessary for expected-loss optimality?} Consider \(G(p)=1-\max_jp_j+p_1\). On a surface \(\mathcal P(q)\) with \(q>q_0\) {the one-leader posteriors all have the same MAP error}, but \(p_1\) depends on which channel leads. Hence \(G\) fails the condition in Theorem~\ref{thm:randomized-ftl}. Under the uniform prior, \(\E_u^\pi {P_{\tau,1}}=\Pp_u(H=1)=1/n\) by iterated conditioning. Adding \(p_1\) therefore shifts every policy's expected loss by the same constant, preserving the MAP optimizers under a mean-time budget or for time-penalized Bayes risk.

\emph{{Worst-channel criterion for time-penalized Bayes risk}.}
For channel identification, averaging the conditional costs of a
declaration \(\widehat H\) over the uniform prior gives at least
\(J_c^\star(u)\) for the {posterior MAP error} in~\eqref{eq:map-loss}.
Random relabeling as in Section~\ref{sec:level-law} makes every
conditional cost equal to the uniform-prior average. Hence
\[
 \inf_{\pi,\widehat H}\max_i
 \{\Pp_{e_i}^\pi(\widehat H\ne i)+c\E_{e_i}^\pi\tau\}=J_c^\star(u)
\]
for a permutation-invariant action set.

\emph{Connection to the Bhattacharyya parameter.} Let \(f_i\) be the observation densities under the hypotheses relative to a common measure{, and let \(P_Y\) be the posterior given \(Y\)}. By Bayes' rule the mixture density cancels in the expectation of the posterior GM, giving \(\E_p z({P_Y})=z(p)\int(\prod_i f_i)^{1/n}\). The integral is Matusita's affinity~\cite{Matusita}. For two hypotheses, \(z(p)=\sqrt{p_1p_2}\) is the posterior Bhattacharyya parameter used in~\cite{KSK}. As explained in Remark~\ref{rem:dolinar}, the relative-convexity argument in~\cite{KSK} compares distributions of the posterior GM at a prescribed time. Here the extremal lemma first compares different posterior shapes at the same GM level. Optimizing over distributions of GM levels at stopping gives {the target-confidence formulas in} \eqref{eq:loss-budget-price}.

\subsection{The tangent chord for the information frontier}\label{app:information-frontier}

\begin{proof}[Proof of the shape of the information gain curve in Section~\ref{sec:losses}]
Let \(f(t(b))=I_n(b)\), with \(t\) and \(I_n\) as in
\eqref{eq:confidence-time} and \eqref{eq:shannon-gain}.
We determine the smallest concave function above \(f\).

\emph{Slope of the curve.} The functions \(I_n,t\) and their first derivatives vanish at \(q_0\). Differentiating \eqref{eq:shannon-gain} and using \eqref{eq:confidence-time} and \eqref{eq:M} gives
\[
 w(s)\coloneqq t''(s)=\frac{2}{{\mathsf{s}} s^2(1-s)^2},\qquad
 \rho(s)\coloneqq\frac{I_n''(s)}{t''(s)}=\frac{{\mathsf{s}}}{2}s(1-s).
\]
At \(b>q_0\) the slope is the weighted average
\[
 R(b)\coloneqq f'(t(b))=\frac{I_n'(b)}{t'(b)}
 =\frac{\int_{q_0}^b\rho(s)w(s)\,\dd s}{\int_{q_0}^b w(s)\,\dd s}.
\]
For \(n=2\), \(\rho\) decreases strictly beyond \(q_0=1/2\), so \(R\) decreases and \(f\) is concave.

Suppose \(n>2\). Differentiating the average shows that the sign of \(R'(b)\) is the sign of
\[
 D(b)=\int_{q_0}^b[\rho(b)-\rho(s)]w(s)\,\dd s.
\]
Since \(D'(b)=\rho'(b)t'(b)\), \(D\) increases from zero up to \(1/2\) and then decreases. At \(b_\dagger=1-q_0\), the endpoint value \(\rho(b_\dagger)=\rho(q_0)\) is strictly smaller than every interior value, so \(D(b_\dagger)<0\). Thus \(R\) first increases and then decreases, with its unique maximum before \(b_\dagger\).

\emph{Tangency and strict improvement.} Both \(I_n''\) and \(t''\) are symmetric about \(1/2\). For \(g=I_n\) or \(g=t\), this gives
\[
 g(b_\dagger)=\int_{q_0}^{b_\dagger}(b_\dagger-s)g''(s)\,\dd s
 =\frac{b_\dagger-q_0}{2}\,g'(b_\dagger).
\]
Consequently \(R(b_\dagger)=I_\dagger/m_\dagger\), the slope of the chord. To compare intermediate targets, put \(K(b)=t(b)R(b)-I_n(b)\). We have \(K(q_0+)=K(b_\dagger)=0\) and \(K'=tR'\). Hence \(K\) first increases and then decreases between these zeros, so it is strictly positive inside. Since \((I_n/t)'=t'K/t^2\), we obtain
\[
 I_n(b)<\frac{I_\dagger}{m_\dagger}\,t(b),\qquad q_0<b<b_\dagger .
\]
The line from the origin to \((m_\dagger,I_\dagger)\) therefore
lies strictly above \(f\) between these points. Its slope agrees
with that of \(f\) at \(m_\dagger\), and the slope of \(f\) decreases
thereafter. Following this line up to \(m_\dagger\) and \(f\) thereafter
gives a concave function. It is the smallest such function above \(f\),
since any concave function above \(f\) must also lie above the chord
joining these two points.
\end{proof}

\phantomsection\label{pf:shannon-budget}
\emph{Meeting the mean-time budget.}
For \(m>0\), set \(b=\max\{1-1/n,1-h_m\}\). Since \(T_\delta(b)\ge t(b)\ge m\),
the \hyperref[pf:loss-guarantees]{construction in Appendix~\ref*{app:terminal-losses}}
runs \(\delta\)-FTL to \(b\) with probability \(m/T_\delta(b)\) and stops
immediately otherwise. The mean time is exactly \(m\), and the expected
gain is at least \(mI_n(b)/T_\delta(b)\), which tends to \(\log n-L_{{\mathsf H}}^\star(m)\)
by \eqref{eq:election-bracket}. For \(m=0\), stop immediately.

\emph{Time-penalized Bayes risk for log loss.}
By the {time-penalized Bayes risk} formula in \eqref{eq:loss-budget-price},
\(J_c^\star(u)=\log n-\max_{q_0\le b<1}\{I_n(b)-ct(b)\}\).
The slope \(R(b)=I_n'(b)/t'(b)\) tends to zero as \(b\uparrow1\),
since both derivatives tend to infinity and
\(I_n''(b)/t''(b)=\rho(b)\to0\).
For \(n>2\), let \(c_\dagger\coloneqq I_\dagger/m_\dagger\).
If \(c>c_\dagger\), stop immediately. At \(c=c_\dagger\), any mixture
of immediate stopping and running to \(b_\dagger\) gives the optimal
limiting cost. For \(0<c<c_\dagger\), {the optimal target confidence} is the
unique \(b>b_\dagger\) satisfying \(R(b)=c\).
For \(n=2\), the slope decreases from \(\rho(1/2)={\mathsf{s}}/8\).
Stop immediately if \(c\ge{\mathsf{s}}/8\) and otherwise use the unique
\(b>1/2\) satisfying \(R(b)=c\).

\subsection[Terminal GM distributions and MAP values from a one-leader prior]{{Terminal GM distributions} and MAP values from a one-leader prior}\label{app:one-leader-prior}

\begin{proof}[Completion of the proof of Theorem~\ref{thm:terminal-law} for \(q>q_0\)]
Recall that the prescribed law \(\mu\) has mean \(\bar q\ge q\).
As long as we observe the initial leader on its ray, its posterior
has mean \(q\). To obtain this mean while reserving some probability
{for a restart at the uniform posterior, set}
\[
 \lambda=\frac{q-q_0}{\bar q-q_0},\qquad
 \rho=\lambda\mu+(1-\lambda)\delta_{q_0},
\]
where \(\delta_{q_0}\) denotes a point mass. The intermediate law
\(\rho\) has mean \(q\). We first produce \(\rho\) on the initial ray
using the action \(a_\star^{(i)}\) of Section~\ref{sec:eligible}
for the initial leader \(i\).

Here is the two-endpoint construction. Stop immediately with
probability \(\rho(\{q\})\). Let \(\rho_-\) and \(\rho_+\) be the
restrictions of \(\rho\) below and above \(q\). Their first deviations
agree,
\[
 d=\int(q-x)\rho_-(\dd x)=\int(y-q)\rho_+(\dd y).
\]
If \(d=0\), the initial atom accounts for all the mass. Otherwise,
with the remaining probability draw endpoints \(x<q<y\) with
unconditional measure \((y-x)\rho_-(\dd x)\rho_+(\dd y)/d\).
End the first part when \({P_{t,i}}\) reaches \(x\) or \(y\).

Since \(x\ge q_0\) and \(y<1\), the entire first part lies on the
initial ray. On this interval \({P_{t,i}}\) is a bounded martingale with
variance rate \({\mathsf{s}} {P_{t,i}}^2(1-{P_{t,i}})^2\). Thus \(t({P_{t,i}})\)
has drift one by \eqref{eq:time-curvature} and \eqref{eq:confidence-time}.
For fixed endpoints this function is bounded up to exit, so applying
It\^o's formula up to the exit time capped at a deterministic time
gives finite mean exit time. The probability of exiting at \(x\) is
\((y-q)/(y-x)\). Integrating the two exit probabilities against the
endpoint measure gives precisely \(\rho_-\) and \(\rho_+\), also
verifying the normalization. Conditioning on the endpoints and
removing the cap gives mean time \(\int t(x)\,\rho(\dd x)-t(q)\)
for this part.

When \(\bar q=q\), we have \(\lambda=1\) and \(\rho=\mu\).
Stopping at the first endpoint therefore realizes \(\mu\) without
switching and attains \eqref{eq:level-law-value} whenever the integral
is finite.

When \(\bar q>q\) and the first endpoint reached is \(q_0\), the
receiver uses an independent draw to decide whether to restart from \(u\).
It restarts with probability \((1-\lambda)/\rho(\{q_0\})\).
If it restarts, it runs the uniform-prior construction in
\hyperref[pf:terminal-law]{Section~\ref*{sec:rayextension}} with a new
{target GM level \(\zeta(B)\)}, where \(B\) is drawn from \(\mu\).
Otherwise, the receiver keeps the first endpoint. This replaces precisely
the mass \((1-\lambda)\delta_{q_0}\) by \((1-\lambda)\mu\), giving law
\(\mu\) at stopping for every \(0<\delta<q_0\). Each part ends almost
surely in finite time, even when \(\int t\,\dd\mu\) is infinite.

When the integral is finite, the second part contributes a {mean time}
tending to \((1-\lambda)\int t(x)\,\mu(\dd x)\). Since \(t(q_0)=0\),
the two parts add to \(\int t(x)\,\mu(\dd x)-t(q)\) in the limit.
Kept endpoints are on the ray, and the uniform-prior argument gives
the limiting loss on continuation. Thus the overall mean loss tends
to \(\int\ell_G\,\dd\mu\).
\end{proof}

\phantomsection\label{pf:ray-map}

\begin{proof}[Proof of Corollary~\ref{cor:ray}]
If \(h=1-q\), declaring channel \(i\) immediately meets both error bounds. Otherwise, let \(b\coloneqq1-h>q\).
Let \(s=\E_p^\pi\max_j {P_{\tau,j}}\) be the mean MAP confidence of a competing policy. By \eqref{eq:generalpotential}, the pointwise bound \(\max_j {P_{\tau,j}}\le {Q_\tau^{\mathrm{ray}}}\) from the converse of Theorem~\ref{thm:uniform}, and convexity and monotonicity of \(t\) in \eqref{eq:confidence-time},
\[
 \E_p^\pi\tau\ge\E_p^\pi t({Q_\tau^{\mathrm{ray}}})-t(q)\ge t(s)-t(q).
\]
{Either MAP error constraint} implies \(s\ge b\), so the mean time is at least \(t(b)-t(q)=[\MFTL(h)-\MFTL(1-q)]/{\mathsf{s}}\).

To approach this bound, use \(a_\star^{(i)}\) for the initial leader until its posterior reaches \(b\) or \(q_0\). {At \(q_0\) we are at the uniform posterior,} so continue by \(\delta\)-FTL to confidence \(b\). If \(q=q_0\), start with this second step. Let \(r\) be the probability of reaching \(b\) in the first step. The unit drift of \(t({P_{t,i}})\) on the ray, as in the proof of Theorem~\ref{thm:terminal-law} above, gives {mean time} \(r\,t(b)-t(q)\) for the first step. The second contributes \((1-r)T_\delta(b)\to(1-r)t(b)\) by \eqref{eq:election-bracket}. The posterior MAP error at stopping is \(1-b\) in every realization.

Substituting the mean time into \eqref{eq:value} gives
\(J_c^\star(p)=\min_{q\le b<1}\{1-b+c[t(b)-t(q)]\}\).
By Corollary~\ref{cor:id-budget-price}, \(1-b+ct(b)\) is strictly convex
with minimizer \(b_c\). The minimizing confidence is therefore \(\max\{q,b_c\}\).
\end{proof}

\section{\texorpdfstring{Three-channel scanning with a {full-support prior}}{Three-channel scanning with a full-support prior}}
\label{app:arbitrary-verification}\label{n3:proofs}

\subsection{Boundary curves}
\label{n3:curve-derivation}\label{app:curves}

\begin{lemma}\label{n3:curve-estimates}\label{lem:curves}\label{n3:curves}
Equations \eqref{n3:leader-ode}--\eqref{n3:runner-asymptote}
admit unique smooth, strictly increasing solutions \(H_L\) and \(H_R\).
The curves intersect at a unique point satisfying
\begin{equation}\label{n3:junction}
 x_*=H_L(y_*),\qquad y_*=H_R(x_*),\qquad x_*>y_*>1.
\end{equation}
Moreover, \(\alpha>0\) in \eqref{n3:coefficients}.
\end{lemma}

\begin{proof}[Proof of Lemma~\ref{n3:curve-estimates}]
\textbf{Derivation of the boundary equations.}
Assume \(T_1\ge T_2\ge T_3\) and write \(h\coloneqq H_L\),
\(g\coloneqq H_R\).
At a tie \(x=y\), symmetry requires \(\mathcal E_x=\mathcal E_y\).
Applying this condition to the two tangents in
\eqref{n3:leader-tangent} and \eqref{n3:runner-tangent} gives
\begin{equation}\label{n3:tie-identity}
 \frac{\mathcal B_y-\mathcal B_x}{u-v}
 =\mathcal B_{xy}+
 \begin{cases}
  \mathcal B_{xx}h'(y), & (u,v)=(h(y),y),\\
  \mathcal B_{yy}g'(x), & (u,v)=(x,g(x)),
 \end{cases}
\end{equation}
where all derivatives of \(\mathcal B\) are evaluated at \((u,v)\).
Substituting \eqref{n3:obstacle} gives \eqref{n3:leader-ode}
and \eqref{n3:runner-ode}.

The boundary \(x=h(y)\) can be written as \(T_1=T_3h(T_2/T_3)\).
At \(T_2=T_3\), symmetry requires \(\widehat E_2(T)=\widehat E_3(T)\).
For \(T_2=T_3<T_1<b\), where \(b\coloneqq T_3h(1)\), differentiating
\eqref{n3:restore} and \eqref{n3:leader-tangent} from the side
\(T_2\ge T_3\) gives
\[
 \widehat E_2(T)-\widehat E_3(T)
 =(T_1-b)(B_c)_{11}(b,T_2,T_3)\bigl(2h'(1)-h(1)\bigr).
\]
Since \((B_c)_{11}>0\), we obtain \(h'(1)=h(1)/2\).
Substitution in \eqref{n3:leader-ode} gives \eqref{n3:leader-seed}.

\noindent\textbf{Properties of the boundary equations.}
By \eqref{n3:leader-ode} and \eqref{n3:runner-ode}, we can write
\begin{equation}\label{eq:elasticities}
 \begin{aligned}
 s_L(y)&\coloneqq\frac{yh'(y)}{h(y)}=s(h(y),y),\qquad
 s_R(x)\coloneqq\frac{xg'(x)}{g(x)}=s(x,g(x)),\\
 s(u,v)&\coloneqq
 \frac{uv\bigl(\lambda-2\log(u/v)+1/u-1/v\bigr)}{(u-v)(u+v+1)},
 \qquad u>v>0.
 \end{aligned}
\end{equation}
To compare the curves, we use the difference of derivatives in
\eqref{n3:tie-identity}. Set
\begin{equation}\label{n3:common-K}
 K(u,v)\coloneqq\frac{uv\bigl(\mathcal B_y(u,v)-\mathcal B_x(u,v)\bigr)}
 {2c(u-v)}=(u+v+1)s(u,v)-u-v,
\end{equation}
and write \(K_L(y)\coloneqq K(h(y),y)\) and \(K_R(x)\coloneqq K(x,g(x))\).

By \eqref{eq:elasticities} and \eqref{n3:common-K},
\(K(u,v)=k\) is equivalent to
\begin{equation}\label{n3:level-K}
 \lambda=z-z^{-1}+2\log z+(1+k)(z-1)/u,\qquad z=u/v.
\end{equation}
For fixed \(u>0\) and \(0\le k\le1\), the right side increases
from zero to infinity as \(z\) increases from one to infinity.
Thus, as \(v\) increases from zero to \(u\), \(K(u,v)\) crosses
each such level exactly once, from below.
Differentiating \eqref{n3:common-K} along the curves and using
\eqref{eq:elasticities} gives
\begin{equation}\label{n3:derivatives-K}
 yK_L'=(1+s_L)\frac{h-yK_L}{h-y},\qquad
 xK_R'=(1+s_R)\frac{xK_R-g}{x-g}.
\end{equation}

\noindent\textbf{The runner-up curve.}
Since \(r^{-1}-r-2\log r\) decreases from infinity to zero on
\((0,1)\), \eqref{n3:runner-asymptote} determines a unique \(r_\infty\).
For each integer \(N\ge1\), solve \eqref{n3:runner-ode} backwards
from \(K(N,g_N(N))=0\). At \(K_R=0\) the second identity
in \eqref{n3:derivatives-K} gives \(K_R'<0\), and at \(K_R=1\)
it gives \(K_R'>0\). Hence \(0<K(x,g_N(x))<1\) for \(x<N\)
as long as the solution exists. The curves \(K=0\) and \(K=1\)
keep \(g_N(x)\) away from \(0\) and \(x\) on compact subintervals
of \(x>0\). The continuation theorem~\cite[Sec.~2.6]{Teschl}
therefore extends the solution to \((0,N]\).

For \(M>N\), \(g_M(N)>g_N(N)\), so uniqueness for the initial value
problem gives \(g_M>g_N\) on \((0,N]\).
By \eqref{n3:common-K}, \(0<g_N'=s(x,g_N)g_N/x<1\).
Dominated convergence in the integral form of \eqref{n3:runner-ode}
on compact intervals gives a solution \(g=\lim_N g_N\).
The limit satisfies \(0\le K_R\le1\). Equality at either endpoint
would require \(K_R'=0\), contradicting \eqref{n3:derivatives-K}.
Thus \(0<K_R<1\) and \(0<s_R<1\) by \eqref{n3:common-K}.
For both \(k=0\) and \(k=1\), \eqref{n3:level-K} gives
\(v/u\to r_\infty\) as \(u\to\infty\).
It follows that \(g(x)/x\to r_\infty\).

For fixed \(x\), both \(v/[(x-v)(x+v+1)]\) and the expression
in parentheses in \eqref{eq:elasticities} increase with \(v\).
Thus \(s(x,v)\) increases wherever positive.
Suppose \(g_1\) and \(g_2\) are distinct solutions satisfying
\eqref{n3:runner-asymptote}. By uniqueness for the initial value
problem, we may assume \(g_1>g_2\) throughout.
Since \(s(x,g_j(x))\to1\) for \(j=1,2\), we have for large \(x\)
\[
 \frac{\mathrm d}{\mathrm dx}\log\frac{g_1(x)}{g_2(x)}
 =\frac{s(x,g_1(x))-s(x,g_2(x))}{x}>0,
\]
contradicting \(g_1/g_2\to1\). This proves uniqueness.

\noindent\textbf{The leader curve.}
The left side of \eqref{n3:leader-seed} increases from zero to
infinity for \(a>1\), so \(a\) is unique.
Initially \(s_L(1)=1/2\) and \(K_L(1)=-a/2\).
While \(s_L>0\) and \(K_L<1\), \eqref{n3:derivatives-K} gives
\(yK_L'>1\). Consequently \(s_L=1+(K_L-1)/(h+y+1)\) increases
and \(z=h/y\) decreases. Since \(y\ge1\), \eqref{n3:level-K} gives
\(\lambda<z-z^{-1}+2\log z+2(1-z^{-1})\), keeping \(z\) away from one.
The solution therefore continues until \(K_L\) reaches one, at finite
\(y\) since \(K_L'>1/y\). Whenever \(K_L=1\), \(yK_L'=2\).
Thereafter \(K_L>1\), so \(z\) increases and stays below
\(1/r_\infty\) by \eqref{n3:level-K}. This gives global existence.

\noindent\textbf{The intersection.}
Since \(K(a,1)<0<K(a,g(a))\), we have \(g(a)>1\).
When \(K_L(y)=1\), \(K_R(h(y))<1\) implies \(g(h(y))<y\).
At any intersection, \(s_L(y)=s_R(h(y))\) by \eqref{eq:elasticities}.
Consequently,
\[
 g'(h(y))h'(y)-1=s_R(h(y))^2-1<0.
\]
Thus the curves intersect exactly once, before \(K_L\) reaches one.
In particular, \(K_L(y)\ge-a/2\) and \(1/2\le s_L(y)<1\)
for \(1\le y\le y_*\).
Finally, \eqref{n3:coefficients} and \eqref{n3:common-K} give
\(\alpha=2cK_R(x_*)/(x_*y_*)>0\).
\end{proof}

\subsection{Properties of the candidate}
\label{app:curvature}

\begin{lemma}\label{lem:candidate}
The candidate \(\widehat E\) satisfies the regularity conditions of
Proposition~\ref{n3:verification} and
\[
 \widehat E_{ii}(T)\ge0,\qquad i=1,2,3,
\]
throughout the continuation region, including the one-sided limits
at its boundaries. Moreover, the three-channel policy
\(\pi_{{\varepsilon}}\) is well defined and satisfies
\eqref{n3:policy-curvature}.
\end{lemma}

\begin{proof}[Proof of Lemma~\ref{lem:candidate}]
\textbf{Matching first derivatives.}
By symmetry, suppose \(T_1\ge T_2\ge T_3\).
Each tangent agrees with \(\mathcal B\) in value and gradient at its
stopping boundary. By \eqref{n3:tie-identity} and \eqref{n3:common-K},
\begin{equation}\label{n3:mixed}
 (\mathcal E_L)_{xy}=\frac{2cK_L}{hy},\qquad
 (\mathcal E_R)_{xy}=\frac{2cK_R}{xg}.
\end{equation}
At \((x_*,y_*)\) both mixed derivatives equal \(\alpha\).
Thus each tangent and the polynomial in \eqref{n3:case-polynomial}
agree there in value, gradient and mixed derivative.
Along \(y=y_*\), the leader tangent and the polynomial, as well as
their \(y\)-derivatives, are affine in \(x\). Hence their values and
gradients agree along the entire common boundary.
The same argument applies to the runner-up tangent along \(x=x_*\).

At \(T_1=T_2\), the derivatives agree by \eqref{n3:tie-identity}
and symmetry of the polynomial. At \(T_2=T_3\), they agree by
\(h'(1)=h(1)/2\), as shown in the proof of Lemma~\ref{n3:curve-estimates}.
Each formula extends smoothly to its boundary. Since the gradients
agree there and the second derivatives are locally bounded,
\(\widehat E\) is locally \(C^{1,1}\).

\noindent\textbf{Nonnegative second derivatives.}
Define
\begin{equation}\label{eq:arm-residual-entry}
 R_i(T)\coloneqq\tfrac12 T_i^2\widehat E_{ii}(T),\qquad
 R_i(x,y)\coloneqq R_i(x,y,1).
\end{equation}
By \eqref{n3:restore}, \(R_i(bT)=bR_i(T)\) for \(b>0\).
It therefore suffices to consider \(T=(x,y,1)\)
with \(x\ge y\ge1\).

Differentiating \(\mathcal E_x(x,x)=\mathcal E_y(x,x)\) along the
diagonal gives \(\mathcal E_{xx}=\mathcal E_{yy}\) there.
For either tangent one of these derivatives vanishes, hence both do.
For fixed \(y\), \((\mathcal E_L)_{yy}\) is affine in \(x\)
and vanishes at \(x=y\). The same holds for
\((\mathcal E_R)_{xx}\) as a function of \(y\).
Thus \eqref{n3:mixed} and \eqref{n3:derivatives-K} give,
for the leader tangent,
\begin{equation}\label{eq:RL}
 \begin{aligned}
 R_1&=0,\\
 R_2&=\frac{y^2}{2}(x-y)\frac{\mathrm d}{\mathrm dy}
       \left(\frac{2cK_L}{hy}\right)
 =c\,\frac{(x-y)(h+y+1)}{h-y}(1-s_L^2)\ge0,
 \end{aligned}
\end{equation}
and for the runner-up tangent,
\begin{equation}\label{eq:RR}
 \begin{aligned}
 R_2&=0,\\
 R_1&=\frac{x^2}{2}(y-x)\frac{\mathrm d}{\mathrm dx}
       \left(\frac{2cK_R}{xg}\right)
 =c\,\frac{(x-y)(x+g+1)}{x-g}(1-s_R^2)\ge0.
 \end{aligned}
\end{equation}
The inequalities follow from \(0<s_L,s_R<1\) on the respective
intervals, as shown in the proof of Lemma~\ref{n3:curve-estimates}.
For the polynomial, \(R_1=R_2=0\).

Holding \(T_1,T_2\) fixed, differentiate \eqref{n3:restore} twice
in \(T_3\) and then set \(T_3=1\). This gives
\begin{equation}\label{n3:third}
 R_3=R_1+R_2+xy\mathcal E_{xy}+c(x+y-1).
\end{equation}
For the runner-up tangent and the polynomial, \(\mathcal E_{xy}>0\).
For the leader tangent, \(K_L\ge-a/2\) and \(h\ge a\), so
\(xy\mathcal E_{xy}=2cxK_L/h\ge-cx\).
Thus \(R_3\ge R_2+c(y-1)\ge0\), and \(R_3(1,1)=0\).

Consider the boundaries inside the continuation region.
Along \(y=y_*\), \(R_1=0\) in both adjacent regions.
Along \(x=x_*\), \(R_2=0\) in both adjacent regions.
At \(x=y\), \(R_1=R_2=0\), and at \(y=1\), \(R_1=0\).
At \(x=y=1\), all three vanish. This verifies the boundary
condition in Proposition~\ref{n3:verification}.

\noindent\textbf{Boundedness.}
By \eqref{n3:stopping-obstacle} and \eqref{n3:restore},
\[
 \frac{\widehat E(T)-c\Psi_3(T)}{S(T)}
 =G\bigl(T/S(T)\bigr)-\frac{\mathcal B(x,y)-\mathcal E(x,y)}{x+y+1}.
\]
Since \(G\) is bounded, it suffices to bound the second term.
It vanishes in the stopping region, and \(x,y\) are bounded in
\eqref{n3:case-leader} and \eqref{n3:case-polynomial}.
It remains to consider \eqref{n3:case-runner}.
Integrating \(\mathcal B_{yy}(x,t)=2c(x+t+1)/t^2\) twice gives
\[
 0\le\frac{\mathcal B(x,y)-\mathcal E_R(x,y)}{x+y+1}
 \le 2c\int_{g(x)}^y\frac{y-t}{t^2}\dd t
 =2c\left(\frac{y}{g(x)}-1-\log\frac{y}{g(x)}\right).
\]
This is bounded since \(s_R<1\) and \eqref{n3:runner-asymptote}
give \(y/g(x)\le x/g(x)\le 1/r_\infty\).

\noindent\textbf{The switching rule.}
When \(x\ge x_*\) and the receiver selects the runner-up \(i\),
let \(j\) be the leader and \(k\) the remaining channel.
Then \(T_{t,j}/T_{t,k}\ge x_*\). While the receiver observes \(i\),
\(T_{t,j}\) and \(T_{t,k}\) stay fixed, so \(x\ge T_{t,j}/T_{t,k}\ge x_*\).
By \eqref{n3:stopping-rule}, \(y>g(x)\ge y_*>1\) until stopping.
Thus channel \(k\) remains the least likely.
Apart from the first entry into \(x\ge x_*\), each switch requires
a log posterior ratio to change by at least \(\log(1+{\varepsilon})\).
Since the log ratios have bounded drift and diffusion coefficients,
they extend continuously to any finite limit of switching times.
Their uniform continuity on finite intervals therefore rules out
infinitely many switches in finite time.

While the observed channel is the leader for \(x<x_*\) or the
runner-up for \(x\ge x_*\), its \(R_i\) vanishes.
We bound \(R_i/S\) when the receiver continues to observe \(i\)
after a change of leader.

If \(x<x_*\) and \(i\) becomes the runner-up, the switching rule
gives \(x\le(1+{\varepsilon})y\). In \eqref{n3:case-leader},
\(h(y)-y\) is bounded away from zero on \([1,y_*]\), so
\eqref{eq:RL} gives \(R_i/S\le C_c{\varepsilon}\).
In \eqref{n3:case-polynomial}, \(R_i=0\).

If \(x\ge x_*\) and \(i\) becomes the leader, again
\(x\le(1+{\varepsilon})y\). Since \(s_R<1\), \(g(x)/x\) decreases with
\(x\), so \(g(x)/x\le y_*/x_*<1\). By \eqref{eq:RR},
\[
 \frac{R_1(x,y)}{x+y+1}
 \le c\,\frac{x-y}{x-g(x)}
 \le\frac{c{\varepsilon}}{1-y_*/x_*}.
\]
Finally, if \(i\) becomes the least likely channel,
\(1\le y\le x\le1+{\varepsilon}\). For small \({\varepsilon}\) only the
leader tangent applies there. Its expression for \(R_3\) in
\eqref{n3:third} is smooth up to \((1,1)\) and vanishes there.
Hence \(R_3/(x+y+1)\le C_c{\varepsilon}\) as well.
These bounds hold when approaching a boundary from any adjacent
continuation region. Thus \eqref{n3:policy-curvature} holds with
\({\eta_\varepsilon}=C_c{\varepsilon}\) for all sufficiently small
\({\varepsilon}>0\), where \(C_c\) depends only on \(c\).
\end{proof}

\section{When does a single speed suffice?}\label{app:measurement-budgets}

\emph{Nonnegative coefficients.}
The speedup in Section~\ref{sec:eligible} relies on assigning opposite
signs to the leader and its rivals. Indeed, if \(a\in B_2\) has
nonnegative coordinates, then
\[
 \|{\mathsf{P}}a\|_2^2=\|a\|_2^2-\frac{1}{n}\Bigl(\sum_i a_i\Bigr)^2
 \le \frac{n-1}{n}\|a\|_2^2\le\frac{n-1}{n}.
\]
Each \(e_i\) attains equality. Thus the nonnegative part of \(B_2\)
is eligible with speed one, and Theorem~\ref{thm:uniform} gives the
same mean times as channel selection.

\emph{An eight-channel counterexample.}
Can permutation symmetry alone ensure that a single factor rescales
the entire mean-time curve? At high confidence the receiver must
distinguish the true channel from every rival. At moderate confidence
it can gain time by testing groups of channels.

\begin{proposition}[{A single speed need not apply at all target confidences}]\label{prop:large-power}
Let \(n=8\), take the uniform prior, and for \(128\le r\le\infty\) let
\[
 \mathcal A_r=\{a:\|a\|_r\le\gamma_r\},\qquad
 \gamma_r=8^{1/r-1/2}\quad(r<\infty),\qquad
 \gamma_\infty=\frac{1}{\sqrt{8}}.
\]
For either the {average or per-realization MAP error constraint}, no
constant \(\lambda>0\) gives minimum {mean time} \(\MFTL(h)/\lambda\)
for every \(0<h<7/8\).
\end{proposition}

\begin{proof}
The set \(\mathcal A_r\) is permutation invariant and lies in \(B_2\)
by H\"older's inequality. Suppose such a \(\lambda\) exists.

\emph{High confidence.}
{Fix a policy \(\pi\) meeting the error bound.}
Under either criterion, the error conditional on each channel is at
most \(8h\). For \(i\ne j\), the event of declaring \(i\) therefore
has probability at least \(1-8h\) under \(i\) and at most \(8h\)
under \(j\). For \(h<1/16\), data processing for relative entropy
and the likelihoods in Appendix~\ref{app:observation-details} give
\[
 (1-16h)\log\frac{1-8h}{8h}
 \le \E_{e_i}^\pi\log\frac{L_i(\tau)}{L_j(\tau)}
 =\frac12\E_{e_i}^\pi\int_0^\tau(a_{t,i}-a_{t,j})^2\dd t
 \le 2\gamma_r^2\E_{e_i}^\pi\tau .
\]
The stopped Brownian integral has mean zero since the drifts are bounded
and the {mean time} is finite. Averaging over \(i\), taking the
infimum over feasible policies, and using
\(\MFTL(h)\sim2\log(1/h)\) from \eqref{eq:Mclosed} as \(h\downarrow0\)
gives
\[
 \lambda\le4\gamma_r^2=\frac{8^{2/r}}{2}\le\frac{8^{1/64}}{2}<0.52.
\]

\emph{Moderate confidence.}
Label the channels by three bits, independent and fair under the prior.
Test one bit at a time, assigning coefficient \(1/\sqrt{8}\) to channels
with bit one and \(-1/\sqrt{8}\) to the others. Each action has
\(r\)-norm \(\gamma_r\). Move to the next bit when either value has
posterior probability \(4/5\). After the third test, declare the channel
specified by the three more likely bit values. Each test's likelihood
depends only on its own bit, so the posterior factors and the declared
channel has posterior probability \((4/5)^3=64/125\) in every realization.

Conditional on either bit value, the log likelihood ratio in its favor
starts at zero, has drift \(\tfrac12(2/\sqrt{8})^2=1/4\), and stops
at \(\pm\log 4\). Capping the test at a deterministic time first bounds
its {mean time} by \(4\log 4\). Removing the cap and averaging over
the two values gives {mean time} \(4(4/5-1/5)\log 4\) per bit, since
the more likely value is correct with probability \(4/5\).
Thus both criteria admit {mean time} \((36/5)\log 4\) at \(h=61/125\).
By \eqref{eq:Mclosed} this requires
\[
 \lambda\ge\frac{5\,\MFTL(61/125)}{36\log 4}>0.54,
\]
a contradiction.
\end{proof}

\section{Search over independent Brownian channels}\label{app:independent}

Bayraktar and Kravitz~\cite{BK} {minimize the time-penalized Bayes risk for independent}
channels via a reflected diffusion. We give a direct proof and show
that the value remains the same if the receiver can revisit channels
and declare any one of them.

Let \(\theta_1,\theta_2,\ldots\) be independent Bernoulli variables with
parameter \(a\in(0,1)\). At time \(t\) the receiver observes channel \(I_t\)
and receives \(\dd Y_t=\theta_{I_t}\dd t+\dd W_t\), where \(W\) is standard
Brownian motion independent of the signals. The information and
predictability conventions are those of Section~\ref{sec:policy-information}.
In this appendix the policy \(\pi\) also specifies which channel
\(D_\tau\) the receiver declares at stopping. In~\cite{BK} each switch
is to a fresh channel and the receiver declares the current one.
In both models the declaration succeeds if \(\theta_{D_\tau}=1\).
Write \(P_{t,i}=\Pp(\theta_i=1\mid\mathcal F_t)\) and \(R=P_{\tau,D_\tau}\).
The posterior probability of error is \(1-R\).

Replacing \(q_0\) in \eqref{eq:M} by the prior \(a\) gives the time curve
\begin{equation}\label{eq:independent-time}
 F_a(x)=2\int_a^x\frac{x-s}{s^2(1-s)^2}\dd s,\qquad 0<x<1 .
\end{equation}
As in \eqref{eq:time-curvature}, \(F_a(a)=F_a'(a)=0\) and
\(F_a''(x)=2/[x^2(1-x)^2]\). Thus \(F_a\) is nonnegative and convex.

\begin{proposition}\label{prop:independent}
For either class of receivers and \(a\le b<1\),
\begin{equation}\label{eq:independent-value}
 \inf_{\pi:\,\E R\ge b}\E\tau
 =\inf_{\pi:\,R\ge b\ {\rm a.s.}}\E\tau=F_a(b).
\end{equation}
For \(c>0\), the infimum of \(\E[1-R+c\tau]\) is
\(1-b_c+cF_a(b_c)\), where \(cF_a'(b_c)=1\) and \(a<b_c<1\).
\end{proposition}

\begin{proof}
\emph{Converse.}
An observation changes only the selected channel's posterior.
Indeed, the prior factors over channels and the likelihood factor
for \(\theta_i\) uses only observations of \(i\). Thus
\[
 \log\frac{P_{t,i}}{1-P_{t,i}}
 =\log\frac{a}{1-a}+\int_0^t\one_{\{I_s=i\}}
             \bigl(\dd Y_s-\tfrac12\dd s\bigr).
\]
As in Appendix~\ref{app:observation-details},
the innovation \(\dd\widebar{W}_t=\dd Y_t-P_{t,I_t}\dd t\) is Brownian
in the receiver's filtration, and
\(\dd P_{t,i}=\one_{\{I_t=i\}}P_{t,i}(1-P_{t,i})\dd\widebar{W}_t\).

By It\^o's formula, \(F_a(P_{t,i})\) has unit drift when \(I_t=i\)
and is constant otherwise. For \(\E\tau<\infty\),
\[
 \E F_a(P_{\tau,i})=\E\int_0^\tau\one_{\{I_t=i\}}\dd t .
\]
The stopped stochastic integral has mean zero because
\(x(1-x)F_a'(x)\) is bounded on \((0,1)\), as follows by
differentiating \eqref{eq:independent-time}. Summing the nonnegative
terms by Tonelli's theorem and retaining the declared channel gives
\begin{equation}\label{eq:independent-sum}
 \E\tau=\E\sum_{i\ge1}F_a(P_{\tau,i})
 \ge \E F_a(R)\ge F_a(\E R).
\end{equation}
The last step uses Jensen's inequality. If \(\E R\ge b\ge a\), then
\(F_a(\E R)\ge F_a(b)\). With exactly one signal among \(n\) channels,
each observation updates all posteriors, so the GM bound
\eqref{eq:generalpotential} plays the role of \eqref{eq:independent-sum}.

\emph{Direct.}
For \(b=a\) stop immediately. Otherwise fix \(0<\delta<a\) and
observe a fresh channel until its posterior reaches \(b\) or
\(\ell=a-\delta\). At \(b\) declare it. At \(\ell\) abandon it and
repeat with a fresh channel. Each trial has finite {mean time},
since the unit drift of \(F_a\) up to exit and its boundedness on
\([\ell,b]\) bound the mean of every truncated exit time.
The posterior is a bounded martingale, so a trial succeeds with
probability \((a-\ell)/(b-\ell)\). The trials are independent with
the same law. Hence the total {mean time} is finite and the
expected number of abandoned channels is \((b-a)/\delta\).
At stopping the declared channel has posterior \(b\), every abandoned
channel has posterior \(\ell\), and every unused channel has posterior
\(a\). The equality in \eqref{eq:independent-sum} therefore gives
\begin{equation}\label{eq:independent-margin}
 \E\tau=F_a(b)+\frac{b-a}{\delta}F_a(a-\delta)
 \longrightarrow F_a(b),
\end{equation}
since \(F_a(a-\delta)=\delta^2/[a^2(1-a)^2]+O_a(\delta^3)\).
Here every switch resets \(F_a\) to zero, so the excess time is
of first order in \(\delta\) for fixed \(b>a\). This proves
\eqref{eq:independent-value}. Minimizing \(1-b+cF_a(b)\) over
\(a\le b<1\) gives the {time-penalized Bayes risk}, since immediate stopping dominates
any rule with \(\E R<a\) and \(F_a'\) increases from zero to infinity
on this interval.
\end{proof}

\end{document}